\makeatletter\@ifundefined{ifanonymous}{\newif\ifanonymous\anonymousfalse}{}\makeatother
\documentclass[11pt,a4paper]{article}
\PassOptionsToPackage{nomath}{lmodern}
\usepackage{float}
\usepackage{labarxiv}
\usepackage{placeins}
\usepackage{etoolbox}

\makeatletter
\patchcmd{\footnoterule}{2.6\p@}{5.6\p@}{}{\PackageError{v11}{Footnote spacing patch failed}{Check the footnote rule definition.}}
\makeatother
\graphicspath{{figures_v11/}{figures_v6/}}
\hypersetup{pdftitle={Decoupling Calibration, Cross-Sectional Ranking, and Execution in Financial News Models}}
\ifanonymous
  \hypersetup{pdfauthor={}}
\else
  \hypersetup{pdfauthor={Haomin Luo and Ersha Li}}
\fi
\labtitle{Decoupling Calibration, Cross-Sectional Ranking, and Execution in Financial News Models}
\labauthors{\au{Haomin Luo}{1,2}, \au{Ersha Li}{2}}
\labaffils{\af{1}{University of Cambridge}, \af{2}{Models$^2$ AI Lab}}
\labdate{2026-10}
\labshorttitle{Calibration, Ranking, and Execution in Financial News Models}
\lababstract{%
Probability calibration, directional discrimination, and portfolio performance measure different properties of financial news models. Evaluating TypeSafe Jev (\texttt{jev-1.13.0}), GPT-5.6-sol, DeepSeek-V4.1-flash, and verbalized Qwen3-8B across 150{,}623 news articles, 103{,}279 ticker-days, and 361 equities over 2019--2023, we document their empirical separation across the evaluated models and samples. Low expected calibration error (ECE), 0.0113 for GPT and 0.0151 for DeepSeek, accompanies probabilities concentrated near one half. On a separate matched-title sample, AUC estimates are close to 0.5 and their confidence intervals include chance performance. Shifting to daily cross-sectional ranking reveals positive ranking information and positive six-factor-adjusted alpha: daily Rank IC reaches 0.0204 for GPT and 0.0241 for DeepSeek. Under five Fama--French factors and momentum adjustment and a fixed deduction of 10 bps/day, long--short spreads deliver net alphas of 11.43 bps/day ($t=3.830$) and 10.92 bps/day ($t=3.541$). Selecting predictions at nominal 10\% confidence coverage selects a subset with higher discrimination, raising 2022--2023 temporal-evaluation AUC to 0.5318 and 0.5306. A separate exploratory consensus portfolio, requiring both models to be in their daily nominal top-20\% confidence tails and agree on direction, records daily Rank IC of 0.0555 ($t=5.596$) on 906 dates and net factor alpha of 60.50 bps/day ($t=6.220$) on 905 dates after measured-turnover costs. Ranking associations are strongest in the close-to-open interval (GPT overnight IC 0.0329, $t=8.60$ vs. 0.0032 intraday), making signal availability and attainable entry prices central to economic interpretation.}
\labkeywords{financial news, calibration, cross-sectional ranking, factor alpha, selective prediction, execution timing}
\ifanonymous
  \labitems{}
\else
  \labitems{\lablinkitem{\faGithub}{https://github.com/hl682}{github.com/hl682}\labsep
    \labmailitem{hl682@cam.ac.uk}\labsep
    \labwebitem{https://www.models2.com}{models2.com}}
\fi
\labfootnote{\noindent\itshape Corresponding author: \href{mailto:hl682@cam.ac.uk}{\textcolor{labblue}{hl682@cam.ac.uk}}\\
  \noindent\upshape\textcopyright{} 2026 Models$^2$. Licensed under \href{https://creativecommons.org/licenses/by/4.0/}{CC BY 4.0}.}
\begin{document}
\makelabtitle

\section{Introduction}\label{sec:introduction}
Natural language processing models are increasingly deployed to extract quantitative signals from unstructured financial text, yet the economic meaning of their outputs depends critically on the evaluation layer. While probability calibration measures whether forecast confidence matches empirical event frequencies, it guarantees neither useful sorting across assets nor actionable profitability after real-world frictions and execution delays. Treating these properties as interchangeable risks mischaracterizing the true informational content of model scores and obscuring the operational conditions required to capture alpha.

This tension is especially pronounced in financial markets, where daily stock-return labels are roughly balanced around zero. Under such conditions, a trivial forecast anchored near the historical base rate can achieve minimal Expected Calibration Error (ECE) while failing completely to resolve individual outcomes. Conversely, small differences across model probabilities can carry rich cross-sectional ranking information, even when their nominal scale appears unsuitable for binary decision-making. Rigorous evaluation of financial news models therefore requires a multi-tier framework that traces textual representations from calibrated probability levels to market-neutral portfolio returns and the specific price horizons over which those returns are formed.

To bridge this gap, we conduct an extensive multi-model evaluation across 150{,}623 news articles, 103{,}279 ticker-days, and 361 equities spanning a five-year period from 2019 through 2023. We benchmark state-of-the-art general-purpose language models (GPT-5.6-sol, DeepSeek-V4.1-flash, Qwen3-8B) alongside TypeSafe Jev (\texttt{jev-1.13.0}), a specialized commercial typed-decision model designed for probability elicitation. Our empirical design integrates granular prompt and modality diagnostics with large-scale cross-sectional portfolio attribution, decomposing returns across trading horizons to examine where ranking associations are concentrated. The matched-title audit and the large body-input portfolio panel differ in inputs, samples, and aggregation units; their comparison does not isolate the effect of changing the evaluation metric alone.

Our findings establish four central contributions:
\begin{enumerate}
  \item \textbf{Calibration and discrimination.} GPT and DeepSeek achieve remarkably low ECE values of 0.0113 and 0.0151 with probabilities concentrated near one half. In the matched-title comparison, binary AUC intervals include chance performance (0.5). This \emph{calibration mirage} demonstrates that low calibration error alone is insufficient to establish predictive utility, making relative cross-sectional ranking an essential complementary benchmark.
  \item \textbf{Cross-sectional factor alpha.} Across 1{,}228 trading days, model scores yield commanding daily Rank ICs of 0.0204 ($t=4.940$) for GPT and 0.0241 ($t=5.810$) for DeepSeek. When mapped into dollar-neutral long--short portfolios under Fama--French five-factor plus momentum attribution, they deliver highly significant net alphas of 11.43 bps/day ($t=3.830$) and 10.92 bps/day ($t=3.541$) after absorbing a fixed 10 bps/day transaction deduction.
  \item \textbf{Confidence selection and model consensus.} Selecting high-confidence predictions (top nominal 10\%) concentrates directional information, lifting 2022--2023 temporal-evaluation AUC to 0.5318 for GPT and 0.5306 for DeepSeek. Synthesizing cross-architecture agreement through an exploratory joint consensus gate yields a daily Rank IC of 0.0555 ($t=5.596$) across 906 book days and a net factor alpha of 60.50 bps/day ($t=6.220$) on 905 dates under measured turnover costs. Because this specification requires 10 names rather than 30, it represents a distinct concentrated portfolio rather than a same-sample causal ablation.
  \item \textbf{Return-window concentration and delayed-entry sensitivity.} Ranking associations are stronger in the close-to-open interval than in the intraday interval (overnight Rank IC 0.0329, $t=8.60$ for GPT vs. 0.0032 intraday), while the specified delayed-entry endpoint yields weaker results. This makes signal availability and attainable entry prices central to economic interpretation.
\end{enumerate}

Together, these results recast financial AI evaluation around relative asset selection, uncertainty filtering, and execution timing. Portfolio ranking uncovers economically viable signals that pooled binary classification systematically leaves unresolved.

\section{Related Work}\label{sec:related}
\paragraph{Calibration and confidence elicitation.}
\citet{guo2017calibration} systematically examine modern neural-network calibration and temperature scaling. Subsequent language-model research distinguishes verbalized confidence from internal token measures and assesses the reliability of various elicitation strategies \citep{tian2023justask,xiong2024confidence,kadavath2022know,geng2023survey}, noting that prompt syntax and linguistic phrasing introduce substantial variation \citep{xia2026calibration}. We extend this literature by connecting probability calibration directly to asset ranking and confidence-selected economic outcomes.

\paragraph{Financial text and return prediction.}
\citet{loughran2011when} establish the necessity of domain-specific dictionaries for analyzing financial disclosures. Recent work connects headline evaluations from large language models to equity returns \citep{lopezlira2023chatgpt}, while emphasizing the perils of look-ahead contamination and entity memorization \citep{glasserman2023lookahead}. FNSPID provides an extensive benchmark linking news to equity prices \citep{dong2024fnspid}. Our study contributes an integrated evaluation connecting probability outputs, cross-sectional portfolio spreads, and the microstructure return windows over which those spreads materialize.

\paragraph{Typed decisions, attribution, and timing.}
TypeSafe formulates Jev's training objective as Reinforcement Learning for Calibrated Decisions \citep{typesafe2026jev}, with applications spanning alignment-failure detection \citep{guo2026justaskjev} and probabilistic coding of crash narratives \citep{rafe2026crash}. Portfolio attribution in asset pricing relies on Fama--French factor models augmented with momentum \citep{fama2015five,carhart1997persistence}, employing Newey--West corrections to account for serial dependence \citep{newey1987hypothesis}. In algorithmic execution, latency studies highlight the critical importance of matching signal arrival with executable price horizons \citep{moallemi2013cost}.

\section{Data and Empirical Design}\label{sec:methods}
\subsection{Models and text inputs}
Our primary comparison evaluates four distinct systems: TypeSafe Jev (\texttt{jev-1.13.0}), GPT-5.6-sol, DeepSeek-V4.1-flash, and Qwen3-8B. Jev queries specify the \texttt{noul} parameter, eliciting an explicit numerical event probability, while score and combined-call variants are examined in prompt diagnostics. For GPT and DeepSeek, headline evaluations follow the verbalized probability protocol with sampling temperature zero and zero recorded reasoning tokens. Qwen's benchmark likewise relies on verbalized probabilities.

Body-input protocols concatenate the article title with available text up to an 8{,}192-character cap. Shorter truncated-body variants and title-only inputs are maintained as distinct diagnostic baselines. Each analysis uses a fixed set of model outputs for its designated sample.

\subsection{Panel construction and diagnostic samples}\label{sec:samples}
The large cross-sectional panel is constructed from 150{,}624 news inputs, sampled with seed 42 and capped at 500 articles per ticker. Complete four-model evaluations are available for 150{,}623 inputs after excluding a single unparsed Qwen output. Aggregating scores by ticker-day yields 103{,}279 observations across 361 equities and 1{,}253 trading sessions. Requiring a minimum breadth of 30 stocks per cross-section defines our primary portfolio sample of 1{,}228 book days from January 3, 2019 to December 19, 2023.

Eligibility requires available article text, successful probability parsing across all four models, and verified price availability. The universe is drawn from the constituent list used for news ingestion; 142 additional constituents lack sufficient textual coverage and are documented in Appendix~\ref{app:provenance}.

Diagnostic samples isolate specific elicitation dimensions: 499 stress-window titles from 2020H1; a 599-title longitudinal prompt study with 148 paired truncated-body observations; 1{,}200 main titles and 800 main bodies for prompt engineering suites; and a dedicated 16{,}555-pair sample for Jev text-length analysis. Each sample maintains its own inference structure and cluster controls.

\subsection{Labels and return windows}\label{sec:clockdefinition}
Let $D$ denote the recorded news date, $T$ the first trading session strictly after $D$ under the label protocol, and $a$ the preceding price anchor session. The baseline return and binary directional label are defined as
\begin{equation}
 r^{cc}_{i,T}=C_{i,T}/C_{i,a}-1,\qquad y_{i,T}=\mathbf{1}\{r^{cc}_{i,T}>0\}.
\end{equation}
Adjusted open and close prices allow an exact multiplicative decomposition:
\begin{equation}
 r^{on}_{i,T}=O_{i,T}/C_{i,a}-1,\quad
 r^{oc}_{i,T}=C_{i,T}/O_{i,T}-1,\quad
 1+r^{cc}_{i,T}=(1+r^{on}_{i,T})(1+r^{oc}_{i,T}).
\end{equation}
This accounting identity holds across all 103{,}279 ticker-days. In addition, an execution-delayed endpoint measures returns from $C_T$ to the following session's close $C_{T+1}$.

Because the news records retained here generally lack reliable intraday arrival times, the anchor close is an analytical baseline rather than an assumed execution fill. The models' training cutoffs and historical exposure are undocumented; the calendar split does not by itself establish contamination-free model evaluation. Section~\ref{sec:timing} uses the window decomposition to establish the price exposure required to realize these returns.

\subsection{Probability metrics and inference}
For predicted probabilities $p_j$, ten-bin equal-width ECE and Brier score are given by
\begin{equation}
 \mathrm{ECE}=\sum_{m=1}^{10}\frac{|B_m|}{N}|\bar y_m-\bar p_m|,
 \qquad \mathrm{BS}=\frac{1}{N}\sum_j(p_j-y_j)^2.
\end{equation}
Area Under the Curve (AUC) assigns half credit to tied positive--negative pairs. A constant 0.5 prediction yields a Brier score of 0.25, while the sample base rate provides descriptive climatology $\pi(1-\pi)$.

Paired bootstrap resampling on 743 session-day clusters ($B=2{,}000$, seed 42) evaluates matched-title differences. Cross-sectional portfolio inference employs Newey--West corrections with five lags and Bartlett kernels.

\subsection{Cross-sectional portfolios and costs}\label{sec:portfolio}
The daily asset signal is the mean probability within each ticker-day. Rank IC measures the daily Spearman rank correlation between model scores and forward returns. On each eligible date, portfolios construct an equal-weighted long leg from the top quintile ($\lfloor n_T/5\rfloor$) and an equal-weighted short leg from the bottom quintile ($\lfloor n_T/5\rfloor$), breaking ties by ticker order. The dollar-neutral factor spread is $R^{LS}_T = r^{long}_T - r^{short}_T$.

Risk attribution estimates the standard Fama--French five-factor model augmented with momentum:
\begin{equation}
 R^{LS}_T=\alpha+\boldsymbol{\beta}^{\top}
 (Mkt\!-\!RF,SMB,HML,RMW,CMA,UMD)_T+\epsilon_T.
\end{equation}
Net alpha reflects the estimated intercept $\alpha$ after deducting portfolio transaction costs. The baseline specification deducts a fixed 10 bps per book day (reflecting a 200\% daily turnover assumption at 5 bps one-way slippage):
\begin{equation}
 c=2.0\times(10/2)/10^4=0.001.
\end{equation}
A measured-turnover specification deducts 5 bps per unit of observed one-way weight turnover. Dollar-volume tiered schedules and short-borrowing fees are analyzed in Section~\ref{sec:friction}.

\subsection{Prespecified endpoints and extended analyses}\label{sec:sequence}
Primary protocols benchmark Jev and GPT, with DeepSeek, Qwen, and ensemble baselines evaluated in parallel. Selective prediction fixes a nominal 10\% coverage threshold on 2022--2023 holdout dates. The multi-model consensus gate was formulated after observing single-model selective results and fixed before its subsequent evaluation. Reported inference is tailored to each specific sample and horizon.
\FloatBarrier

\section{Calibration and Discrimination}\label{sec:calibration}
\subsection{The calibration mirage}
In full-body panel evaluations, GPT and DeepSeek achieve near-zero ECE values of 0.0113 and 0.0151, compared with 0.0768 for Jev and 0.1398 for Qwen (Table~\ref{tab:bodycal}). Their threshold accuracies are 0.5141 and 0.5120 against an unconditional positive frequency of 0.5196, yielding Brier scores near 0.25.

\begin{table}[!htbp]\centering
\includegraphics[width=\linewidth]{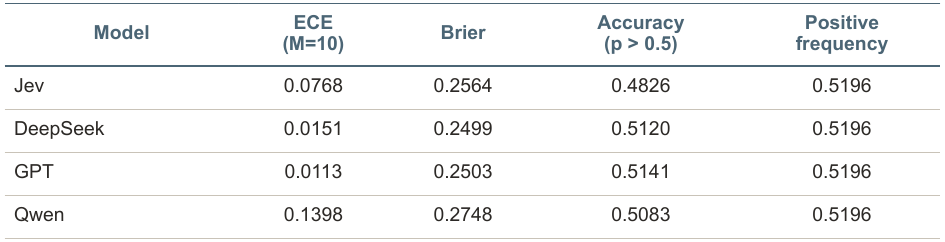}
\caption{Probability calibration metrics on the four-model body-input panel ($N=150{,}623$). ECE uses ten equal-width bins; accuracy applies the 0.5 threshold.}\label{tab:bodycal}
\end{table}

\begin{figure}[!htbp]\centering
\includegraphics[width=\linewidth]{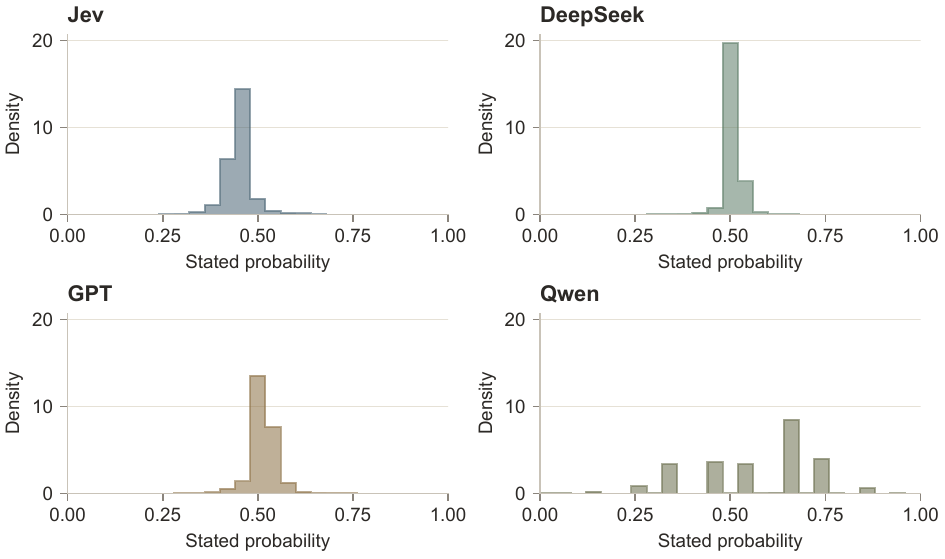}
\caption{Probability density distributions on the 150{,}623-item body panel across common probability axes.}\label{fig:models}
\end{figure}

\begin{figure}[!htbp]\centering
\includegraphics[width=\linewidth]{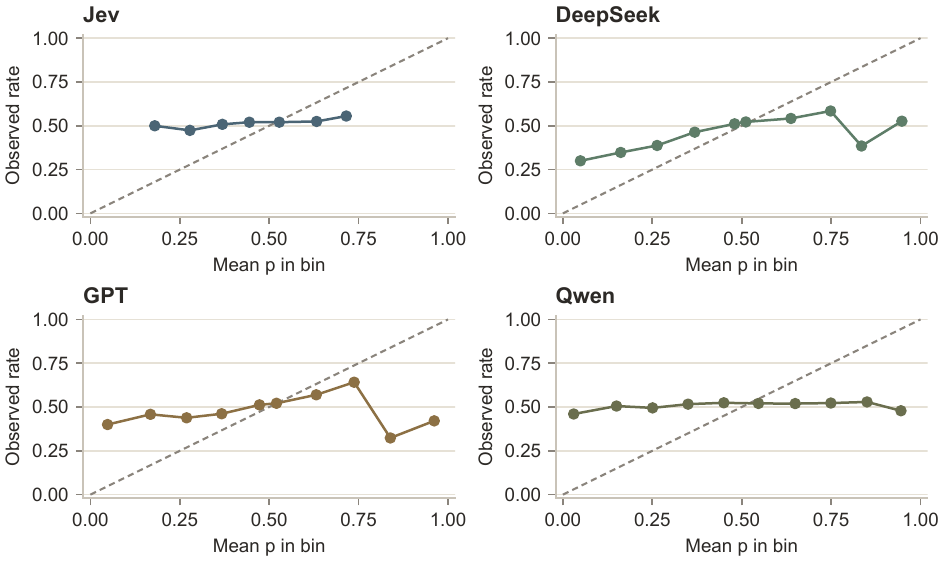}
\caption{Equal-width reliability diagrams on the 150{,}623-item body panel. The dashed diagonal denotes perfect calibration.}\label{fig:models_reliability}
\end{figure}

Inspecting the underlying score distributions reveals what we term the \emph{calibration mirage} (Figures~\ref{fig:models}--\ref{fig:models_reliability}). For a constant forecast $p=c$, calibration error collapses to $\mathrm{ECE}=|\pi-c|$. When both the base rate and predictions hover near one half, ECE can be exceptionally small without the model resolving any individual outcomes. While model predictions are not strictly constant, their concentration around 0.5 demonstrates that low calibration error alone cannot serve as proof of economic utility.


\subsection{Matched-title baseline}
\begin{figure}[H]\centering
\includegraphics[width=\linewidth]{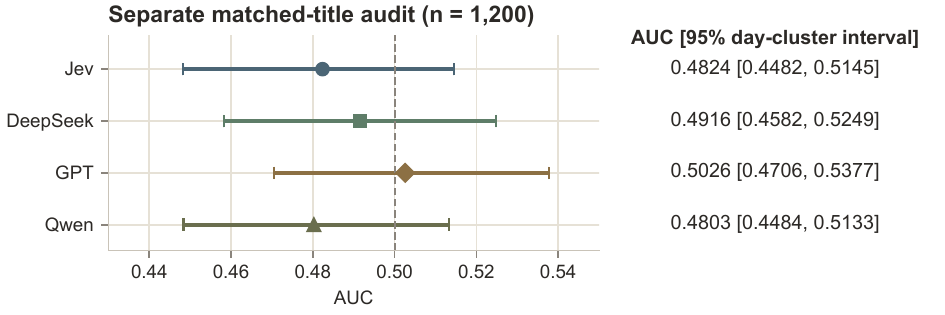}
\caption{Bootstrap AUC estimates and 95\% confidence intervals on the 1{,}200 matched-title sample. The reference line marks chance performance (0.5).}\label{fig:models_auc}
\end{figure}

Evaluating 1{,}200 identical titles isolates headline discrimination across models (Table~\ref{tab:titlecal}). Point AUC estimates range from 0.4803 to 0.5026, with all cluster-bootstrap intervals containing 0.5 (Figure~\ref{fig:models_auc}). While GPT and DeepSeek maintain lower ECE and Brier scores than Jev and Qwen, raw headlines provide minimal directional separation. The matched-title audit and the large body-input portfolio panel differ in inputs, samples, and aggregation units; their comparison does not isolate the effect of changing the evaluation metric alone. This headline-level baseline directly motivates ingesting full article bodies and aggregating scores into cross-sectional rankings.

\begin{table}[H]\centering
\includegraphics[width=\linewidth]{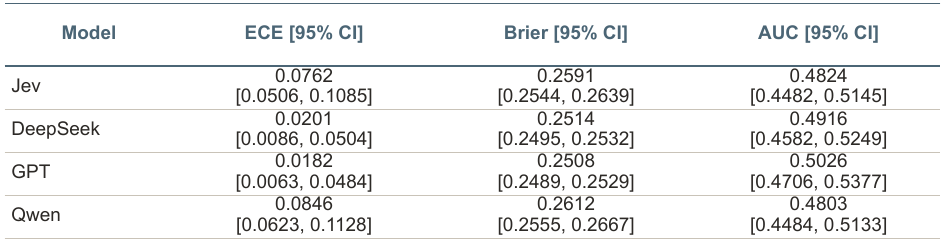}
\caption{Performance across four models on 1{,}200 shared titles under paired session-day bootstrap resampling ($B=2{,}000$, 743 clusters).}\label{tab:titlecal}
\end{table}

\subsection{Complement queries and input sensitivity}
Testing Jev on complementary directional prompts reveals a persistent elicitation divergence. Query P2a asks for the probability of a positive return, while P2b asks for a non-positive return. Denoting raw probabilities by $\mathrm{noul}$, probability coherence requires $\delta = \mathrm{noul}_{P2a} + \mathrm{noul}_{P2b} - 1 = 0$. In practice, mean $\delta$ is $-0.0755$ ($[-0.0768, -0.0741]$) on titles and $-0.0736$ ($[-0.0752, -0.0718]$) on bodies.

In the 16{,}555-item Jev length study, confidence distance $|p-0.5|$ systematically compresses from 0.0698 in the bottom length quartile to 0.0562 in the top quartile. Furthermore, Jev outputs correlate moderately with Loughran--McDonald financial sentiment dictionary scores ($\rho=0.222$), even though dictionary scores show near-zero correlation with the binary next-session return label ($\rho=0.0017$, 95\% CI $[-0.0133, 0.0172]$ on titles, Appendix~\ref{app:diagnostics}).

\subsection{Mathematical limits of score recalibration}
Monotonic post-hoc recalibration cannot generate discrimination absent from the raw scores. While strictly increasing transformations preserve empirical AUC exactly, non-decreasing maps (such as isotonic regression) can collapse distinct scores into ties. Chronological recalibration on 59{,}709 training items (2019--2021) evaluated on 90{,}914 test items (2022--2023) shows that optimal temperature scaling over $[0.05, 20]$ reaches the upper search boundary ($T=20$ for Jev and Qwen). Improving probability calibration remains mathematically distinct from enhancing asset ranking (Appendix~\ref{app:theory}).
\FloatBarrier

\section{Cross-Sectional Ranking and Factor Alpha}\label{sec:ranking}
\subsection{Daily cross-sectional ordering}
Transitioning from binary classification to daily cross-sectional ranking unleashes strong, statistically significant economic signals (Table~\ref{tab:factor}). GPT achieves a daily Rank IC of 0.0204 ($t=4.940$), and DeepSeek reaches 0.0241 ($t=5.810$). Jev and Qwen achieve Rank ICs of 0.0095 ($t=2.183$) and 0.0130 ($t=3.046$), while an equal-weighted ensemble yields 0.0181 ($t=4.141$). Sector-demeaned Jev records 0.0054 ($t=1.463$).

\begin{table}[!htbp]\centering
\includegraphics[width=\linewidth]{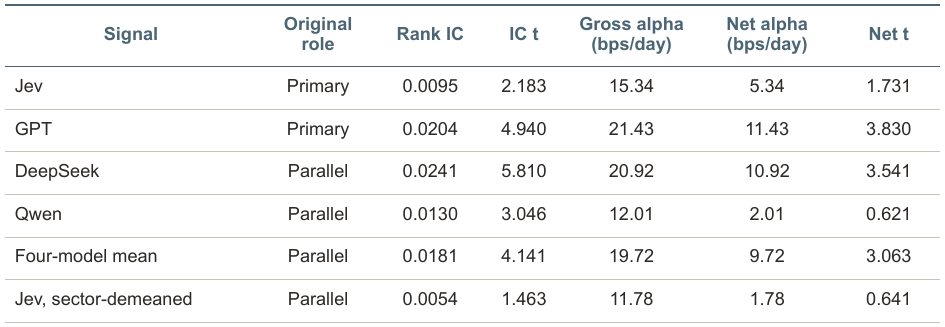}
\caption{Cross-sectional portfolio performance across 1{,}228 trading days ($n_T \ge 30$). Net alpha deducts a fixed 10 bps/day friction under five-lag Newey--West errors.}\label{tab:factor}
\end{table}

\begin{figure}[!htbp]\centering
\includegraphics[width=\linewidth]{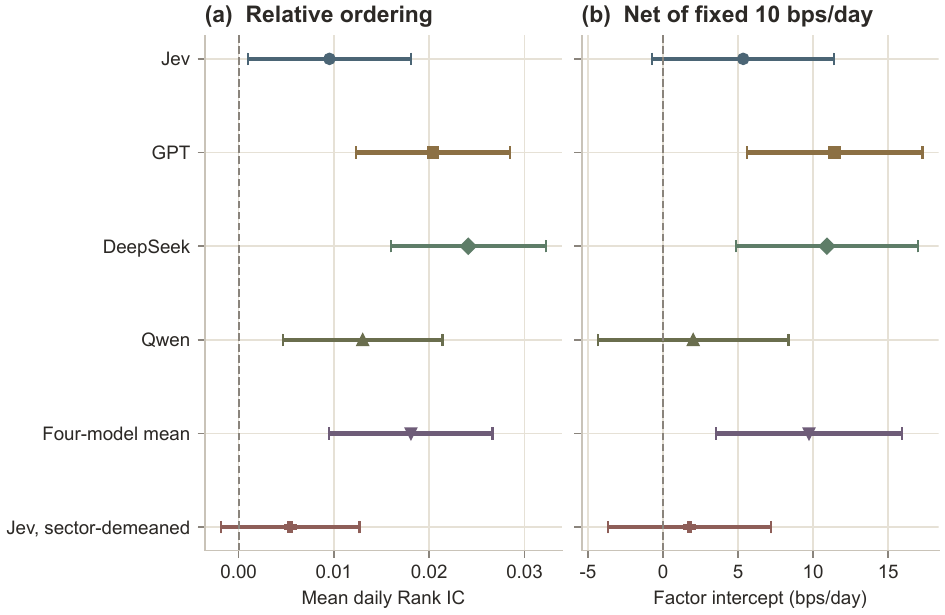}
\caption{Daily Rank IC and net factor alpha across all six specifications. Error bars denote $\pm 1.96$ Newey--West standard errors.}\label{fig:factor}
\end{figure}

Daily Rank IC evaluates relative sorting across assets within each trading session, neutralizing market-wide daily swings. Aggregating multiple news items per ticker-day further dampens idiosyncratic article noise. As a result, cross-sectional evaluation uncovers robust signals that pooled binary metrics systematically miss.

\subsection{Net factor alpha and cost resilience}
Mapping model scores into long--short factor spreads generates substantial economic returns. Gross six-factor alpha reaches 21.43 bps/day for GPT and 20.92 bps/day for DeepSeek. After deducting a conservative fixed friction of 10 bps/day, net alphas remain highly significant at 11.43 bps/day ($t=3.830$) for GPT and 10.92 bps/day ($t=3.541$) for DeepSeek. Jev delivers a positive gross alpha of 15.34 bps/day and a net alpha of 5.34 bps/day ($t=1.731$). Qwen records net alpha $t=0.621$, while the four-model mean yields $t=3.063$.

These results show positive historical alpha after adjustment for the included factors across the reported portfolio variants. Under median aggregation and reduced breadth requirements ($n_T \ge 10$), net-alpha $t$-statistics for GPT and DeepSeek consistently exceed 3.0 (Appendix~\ref{app:books}).

\FloatBarrier

\section{Confidence Selection and Model Consensus}\label{sec:selective}
\subsection{Confidence selection and discrimination}
We define model confidence as distance from neutrality, $|p-0.5|$. On the 2022--2023 next-session-year evaluation slice (90{,}966 items), isolating high-confidence predictions in the top nominal 10\% tail sharply increases binary discrimination: temporal AUC advances to 0.5318 for GPT ($[0.5183, 0.5462]$) and 0.5306 for DeepSeek ($[0.5188, 0.5438]$), both significantly above chance (Table~\ref{tab:selective}). Jev reaches 0.5128 and Qwen 0.5138.

\begin{table}[!htbp]\centering
\includegraphics[width=\linewidth]{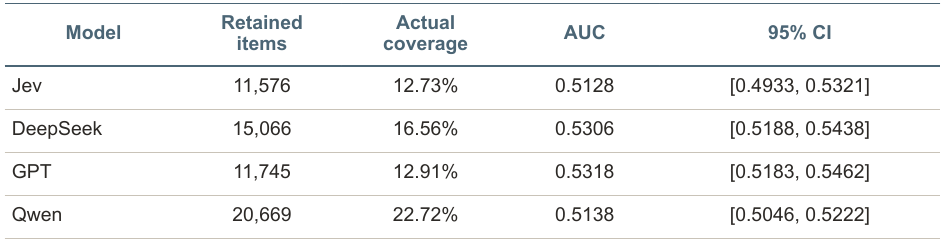}
\caption{Selective prediction at the nominal 10\% confidence threshold on the 2022--2023 next-session-year evaluation slice ($B=2{,}000$ cluster resamples).}\label{tab:selective}
\end{table}

\begin{figure}[!htbp]\centering
\includegraphics[width=\linewidth]{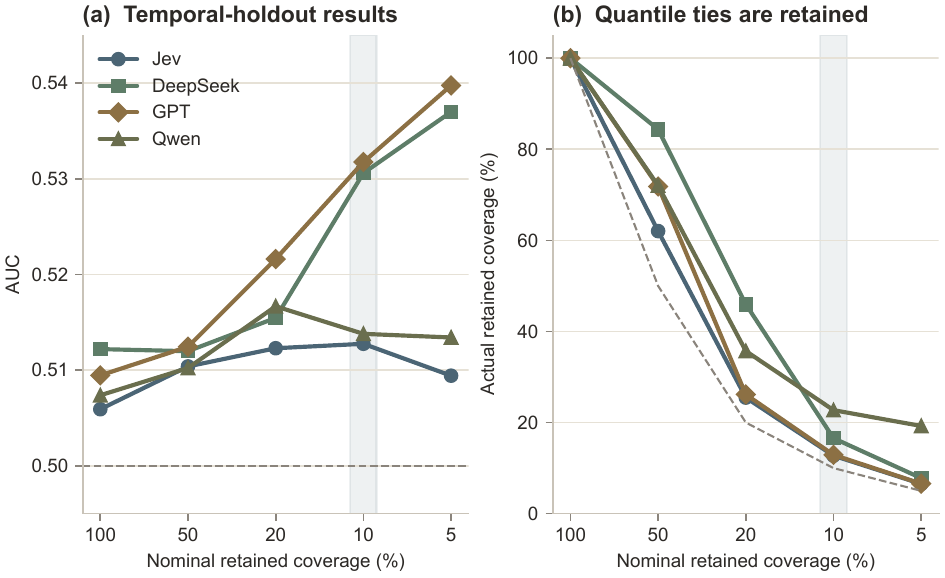}
\caption{Selective prediction grid: (a) AUC across nominal confidence cutoffs on the 2022--2023 evaluation slice; (b) Realized versus nominal coverage under score ties.}\label{fig:selective}
\end{figure}

At the nominal 5\% threshold, AUC reaches 0.5398 for GPT and 0.5370 for DeepSeek (Figure~\ref{fig:selective}). Model confidence serves as an effective endogenous filter, selecting a subset with higher discrimination from ambiguous headline noise.

\subsection{Multi-model consensus gating}
We evaluate whether joint confidence and directional agreement identify a subset with stronger historical ranking and portfolio performance. The exploratory consensus gate requires concurrent nominal top-20\% confidence tails and strict directional agreement between GPT and DeepSeek.

\begin{table}[!htbp]\centering
\includegraphics[width=\linewidth]{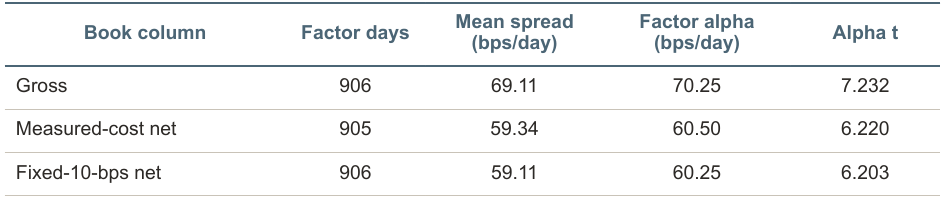}
\caption{Consensus portfolio results requiring joint nominal top-20\% confidence and directional agreement between GPT and DeepSeek. Gross and fixed-cost results use 906 dates; measured-turnover net results use 905 dates.}\label{tab:gate}
\end{table}

The separate consensus portfolio records a daily Rank IC of 0.0555 ($t=5.596$) across 906 book days (Table~\ref{tab:gate}). Under empirical turnover costs, net six-factor alpha reaches 60.50 bps/day ($t=6.220$) across 905 dates (omitting the initial formation date which lacks prior weights). The fixed-10-bps counterpart yields 60.25 bps/day ($t=6.203$) on 906 dates.

The gate retains 19{,}058 ticker-days, or 18.45\% of the full panel. Threshold ties induce individual tail shares of 26.0\% for GPT and 45.5\% for DeepSeek. The gated book requires ten selected names, compared with thirty in the main specification, with average one-way turnover of 1.945. Its performance is therefore reported as a separate concentrated portfolio result rather than a same-sample estimate of incremental improvement over the main book.
\FloatBarrier

\section{Return Windows and Signal Timing}\label{sec:timing}
\subsection{The overnight concentration}
Decomposing close-to-close returns into overnight ($C_a \to O_T$) and intraday ($O_T \to C_T$) components uncovers a striking microstructure pattern. Predictive power is concentrated predominantly in the overnight window: GPT achieves an overnight Rank IC of 0.0329 ($t=8.60$), compared with an intraday IC of 0.0032 ($t=0.80$). DeepSeek mirrors this behavior, with an overnight IC of 0.0307 ($t=7.80$) versus an intraday IC of 0.0075 ($t=1.81$, Table~\ref{tab:overnight}).

\begin{table}[!htbp]\centering
\includegraphics[width=\linewidth]{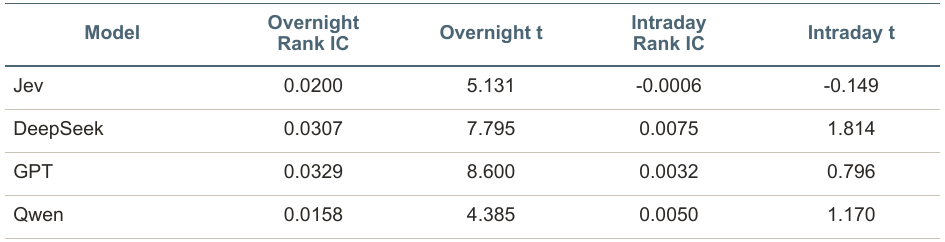}
\caption{Return-window decomposition across 1{,}228 trading sessions under five-lag Newey--West standard errors.}\label{tab:overnight}
\end{table}

\begin{figure}[!htbp]\centering
\includegraphics[width=\linewidth]{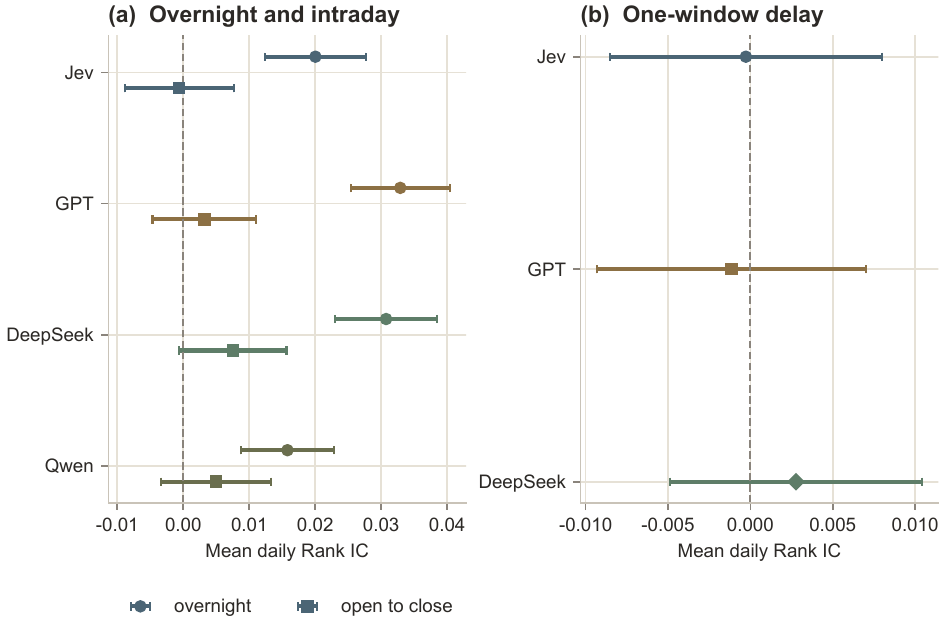}
\caption{Predictive information across horizons: (a) Overnight vs. intraday Rank IC; (b) Execution-delayed payoffs.}\label{fig:timing}
\end{figure}

Item-level AUC confirms this asymmetry: overnight AUC reaches 0.5119 for GPT and 0.5134 for DeepSeek, while intraday intervals span 0.5. Ranking associations are strongest in the close-to-open interval.

\subsection{Delayed-entry sensitivity}\label{sec:delayed}
This overnight concentration establishes a critical operational boundary. An opening-auction purchase starts exposure at the opening price and does not capture the preceding close-to-open move. Capturing the overnight gap would require positions entered prior to the open or executable after-hours mechanisms. Assessing capture requires time-stamped signal availability and matching attainable entry prices.

Evaluating an execution-delayed window ($C_T \to C_{T+1}$) under the original stock selection reveals that the ranking association attenuates rapidly once the initial session has passed (Table~\ref{tab:lag}). Lag-1 Rank IC is $-0.00115$ for GPT ($t=-0.275$), $0.00277$ for DeepSeek ($t=0.710$), and $-0.00027$ for Jev ($t=-0.064$), with gross spread means of $-5.57$, $-2.19$, and $-4.57$ bps/day. After measured turnover deductions, net alpha statistics are $-5.499$ for GPT and $-4.287$ for DeepSeek. Longer holding-window results are mixed (DeepSeek 5-day net mean $t=2.020$ vs. GPT $0.704$, Appendix~\ref{app:books}) and do not establish a universal signal half-life.

\begin{table}[!htbp]\centering
\includegraphics[width=\linewidth]{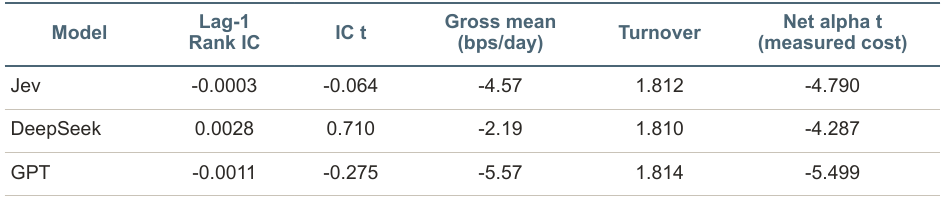}
\caption{One-window delayed execution ($C_T \to C_{T+1}$) under the original stock selection across 1{,}228 trading days.}\label{tab:lag}
\end{table}
\FloatBarrier

\section{Cost Tolerance and Contextual Evidence}\label{sec:friction}
\subsection{Cost tolerance and breakeven thresholds}
The strategy exhibits strong resilience to transaction frictions. Solving for the constant daily deduction that reduces the six-factor alpha statistic to $t=2.0$ yields friction tolerances of 15.463 bps/day for GPT and 14.752 bps/day for DeepSeek (Table~\ref{tab:breakeven}). Distinct from alpha thresholds, the deductions offsetting the sample gross spread mean are 20.706 bps/day for GPT and 20.089 bps/day for DeepSeek.

\begin{table}[!htbp]\centering
\includegraphics[width=\linewidth]{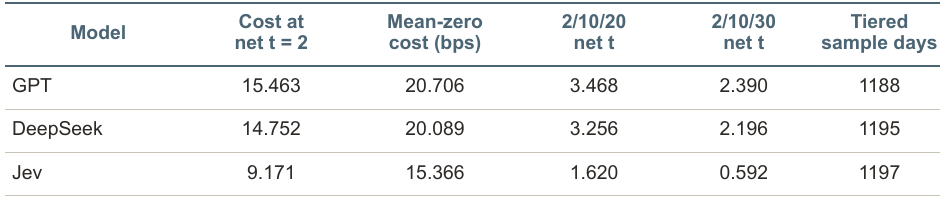}
\caption{Transaction cost tolerance and liquidity-tiered fee scenarios. Tiers assign round-trip charges based on 60-day median dollar volume.}\label{tab:breakeven}
\end{table}

\begin{figure}[!htbp]\centering
\includegraphics[width=\linewidth]{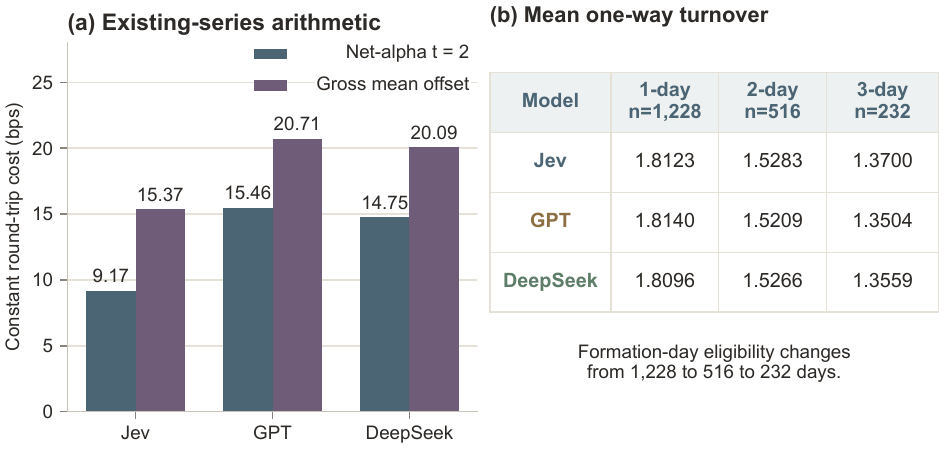}
\caption{Cost diagnostics: (a) Breakeven friction thresholds; (b) Mean one-way turnover across smoothing horizons.}\label{fig:costs}
\end{figure}

Under a penalized liquidity-tiered schedule based on trailing 60-day median dollar volume (charging 2 bps for liquid, 10 bps for mid-tier, and 30 bps for low-volume equities), net factor alphas remain solidly significant at $t=2.390$ for GPT and $t=2.196$ for DeepSeek.

\subsection{Leg attribution and earnings conditioning}
Both long and short positions contribute: for GPT, long excess returns relative to the equal-weighted cross-sectional benchmark provide 55.8\% of spread gains, while short excess returns account for 44.2\%. Short-side mean excess returns remain statistically significant ($t>2.0$) even after deducting an illustrative 5\% annual borrow fee (Appendix~\ref{app:context}).

Conditioning on an earnings-word subset matching terms such as \texttt{earnings} or \texttt{eps} (covering 59.4\% of articles) amplifies ranking power: the hit-minus-non-hit Rank IC difference is +0.0273 ($t=3.392$) for GPT and +0.0337 ($t=4.294$) for DeepSeek. The earnings-word subset has higher Rank IC under this text-based partition.

Conditioning on trailing dollar-volume terciles yields negative low-minus-high differences ($t=-0.669$ for GPT, $-1.394$ for DeepSeek), indicating that under these partitions no statistically significant concentration in low-volume stocks is detected. Contemporaneous market-return conditioning shows positive overnight IC in the lowest market tercile, describing retained relative ordering during down days.
\FloatBarrier

\section{Discussion}\label{sec:discussion}
Our findings demonstrate that probability calibration, cross-sectional ranking, and execution timing reflect decoupled capabilities. Ultra-low ECE can accompany probabilities concentrated near one half, whereas cross-sectional ranking extracts robust six-factor-adjusted alpha from the very same scores. Confidence selection and multi-model consensus further enhance discrimination and portfolio performance by identifying subsets with stronger historical signals.

The concentration of ranking association in the close-to-open interval makes the timing of exposure central to implementation. The available data do not identify the within-window path of news incorporation; prospective evaluation should record signal arrival, scoring, order submission, and execution prices.

\section{Limitations and Practical Considerations}\label{sec:limitations}
\paragraph{Universe construction and timestamp resolution.}
Our evaluation relies on a five-year panel of 361 equities with available news and price histories rather than a dynamic, point-in-time index reconstruction; 142 constituents from the collection list are unrepresented. Moreover, because the news records retained here generally lack reliable intraday arrival times, our baseline aligns signals at the daily session level. While price-window decomposition isolates the overnight move as the primary locus of ranking association, quantifying real-time capture requires granular arrival, scoring, order, and fill timestamps.

\paragraph{Consensus generalization and statistical dependencies.}
Multi-model consensus was formulated as an exploratory extension following single-model observations. While its parameters were held strictly frozen during evaluation, out-of-sample replication across different macro regimes remains essential to confirm the stability of this interaction. Additionally, Newey--West corrections address serial dependence within each specification; the reported tests are not jointly adjusted for multiple comparisons.

\paragraph{Execution frictions and institutional transfer.}
While our backtests incorporate fixed 10 bps fees, turnover-scaled costs, and volume-tiered slippage schedules, live implementation must address venue-specific microstructure constraints, including order-book depth, price impact, and borrow availability for short legs. Bridging retrospective factor alpha and realized returns requires prospective evaluation with time-stamped signals and executable entry and exit prices.

\section{Conclusion}\label{sec:conclusion}
Financial news models encode valuable economic information that becomes evident when evaluation moves beyond raw probability calibration to cross-sectional ranking. Across 150{,}623 news articles spanning five years, GPT and DeepSeek produce positive mean daily rank correlations, translating into Fama--French six-factor net alphas of 11.43 and 10.92 bps/day ($t=3.830$ and $3.541$) after a fixed 10 bps/day transaction penalty. Confidence selection identifies subsets with higher discrimination, while the exploratory consensus portfolio records stronger historical performance (daily Rank IC of 0.0555, $t=5.596$; net factor alpha of 60.50 bps/day, $t=6.220$ under measured turnover costs) under its distinct sample and portfolio construction.

Crucially, return-window decomposition reveals that this informational advantage is more strongly associated with the close-to-open interval, directly connecting NLP evaluation to market microstructure. These findings yield three guiding principles for quantitative research: evaluate calibration and relative ranking as decoupled objectives, evaluate confidence-selected subsets, and align the return horizon strictly with the execution clock. Together, they establish a coherent empirical framework for evaluating financial language models and designing prospective execution studies.

\section*{Conflict of Interest}
The authors declare no commercial relationship with TypeSafe AI or the evaluated model providers.

\section*{Reproducibility and Data Availability}
The accompanying source package contains the manuscript source and figure and table assets. Reproducing the empirical analyses additionally requires the model outputs and underlying research data, which are not included in that package. Appendix~\ref{app:provenance} describes sample construction, consistency checks, and measurement definitions.
\FloatBarrier
\bibliography{refs}
\appendix
\section{Appendix}\label{app:all}

\subsection{Sample construction and measurement definitions}\label{app:provenance}
\subsubsection{Sample construction and consistency checks}
The four-model intersection contains 150{,}623 complete inputs from 150{,}624 news items, after excluding one unparsed Qwen response. All remaining probabilities are parsed and finite. Verified open, high, low, and close prices are available for all 103{,}279 ticker-days. Price coverage includes 67 supplementary series, validated against the panel's adjusted returns by requiring absolute differences below $10^{-4}$ on overlapping observations. The multiplicative return-component identity holds within numerical precision across the panel.

Sample eligibility is defined specifically per analytical endpoint. The large panel spans 1{,}253 next-session dates, of which 1{,}228 satisfy the primary 30-stock cross-sectional floor, 1{,}250 satisfy a 10-stock floor, and three contain fewer than 10 stocks. Trading days with fewer than 30 qualifying equities (25 dates) are excluded from the main book rather than assigned zero returns. Chronological recalibration partitions data by the anchor session's year (59{,}709 items in 2019--2021 for training and 90{,}914 items in 2022--2023 for evaluation). In contrast, selective prediction splits by the next-session calendar year, yielding 90{,}966 evaluation items across 497 dates on the 2022--2023 next-session-year evaluation slice.

\subsubsection{Outcome definitions and probability channels}
The diagnostic comparisons use next-session return labels, including the 499-title common intersection and the 599-title longitudinal panel. The four-model title benchmark reports verbalized probabilities. In complement query experiments, prompt P2b measures the probability of a non-positive return. Its upward directional transformation is $1-\mathrm{noul}_{P2b}$, while its raw untransformed response is evaluated in complement sums with P2a.

Given partial overlap across diagnostic subsets, inference is conducted within each prespecified sample rather than pooled into an aggregate meta-analysis.
\FloatBarrier

\subsection{Diagnostic samples and input comparisons}\label{app:diagnostics}
\subsubsection{Stress-window comparison}
\begin{figure}[!htbp]\centering
\includegraphics[width=\linewidth]{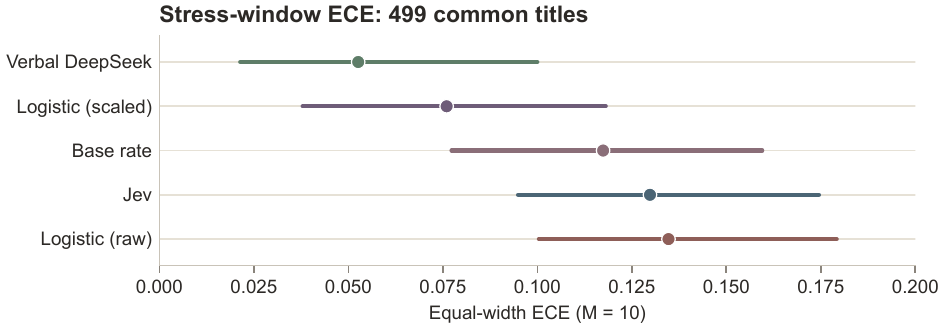}
\caption{Equal-width ECE estimates and 95\% bootstrap intervals on the 499 stress-window titles.}\label{fig:stageA}
\end{figure}

\begin{figure}[!htbp]\centering
\includegraphics[width=\linewidth]{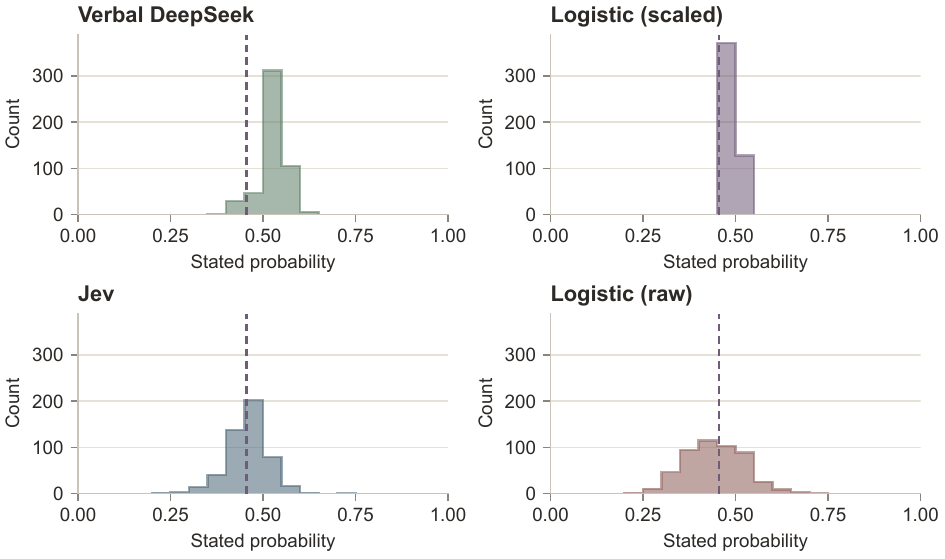}
\caption{Probability distributions across systems on the 499 stress titles. Dashed lines mark the training base rate (0.455733).}\label{fig:stageA_distribution}
\end{figure}

\begin{figure}[!htbp]\centering
\includegraphics[width=\linewidth]{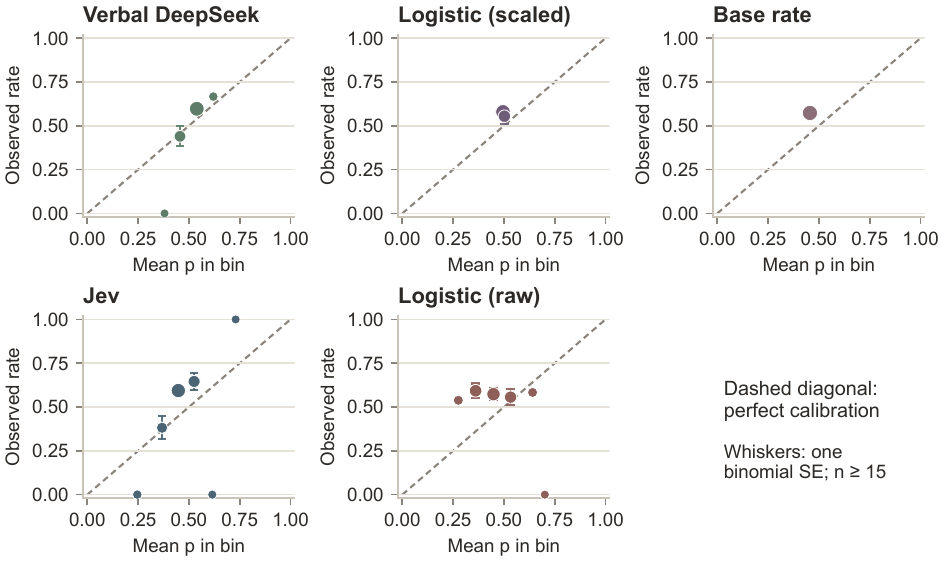}
\caption{Reliability diagrams on the 499 stress titles. Point areas reflect sample density; error bars show one binomial standard error for bins with $n \ge 15$.}\label{fig:stageA_reliability}
\end{figure}

Table~\ref{tab:stageA} and Figures~\ref{fig:stageA}--\ref{fig:stageA_reliability} report benchmark evaluations on 499 common titles across four equities during the volatile 2020H1 period. Baseline comparisons include a bag-of-words logistic model, its temperature-scaled variant, and the historical training base rate. The base probability is 0.455733, compared to an empirical positive frequency of 0.5731 in the evaluation window.

Verbal DeepSeek attains the lowest point estimates for ECE and Brier score. Overlapping intervals reflect sampling uncertainty across the four tickers in this stress period. Brier Skill Scores (BSS) are calculated relative to the training base rate on identical rows.

\begin{table}[!htbp]\centering
\includegraphics[width=\linewidth]{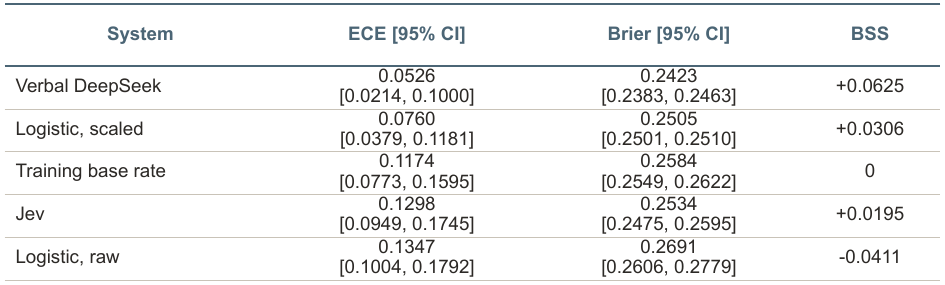}
\caption{Performance on the 2020H1 stress-window panel ($N=499$). Bootstrap intervals use 1{,}000 news-row resamples (seed 42). BSS is measured relative to the training base-rate Brier score.}\label{tab:stageA}
\end{table}

\subsubsection{Years, prompts, and truncated modality}
Table~\ref{tab:stageB} examines year-by-year calibration under default prompting (P0). The 2019 baseline is estimated in-sample, whereas subsequent years employ expanding historical windows. Jev's point ECE is lower than the historical base rate in 2022. Because calendar coverage varies across early years, these year-by-year estimates reflect evolving market regimes and sample composition rather than secular model drift.

On the pooled 599-title panel, combined-call prompting (P1) reduces ECE from 0.0970 (P0) to 0.0412, compared to the base-rate control of 0.0009. P1 improves this point comparison with P0 but does not outperform the base. In a separate 148-item paired modality test, title ECE is 0.0436, truncated body ECE is 0.0616, and the base rate is 0.0779. Approximately 61\% of inputs in that arm reach a 4{,}096-character limit. This truncated-body comparison uses a 4{,}096-character cap, distinct from the 8{,}192-character cap in the main panel.

\begin{table}[!htbp]\centering
\includegraphics[width=\linewidth]{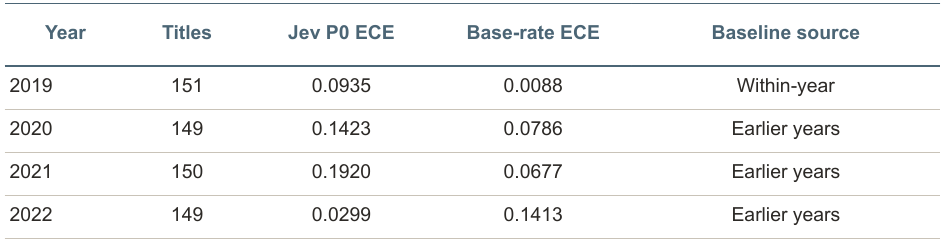}
\caption{Year-specific ECE point estimates on the 599-title next-session panel.}\label{tab:stageB}
\end{table}

\begin{figure}[!htbp]\centering
\includegraphics[width=\linewidth]{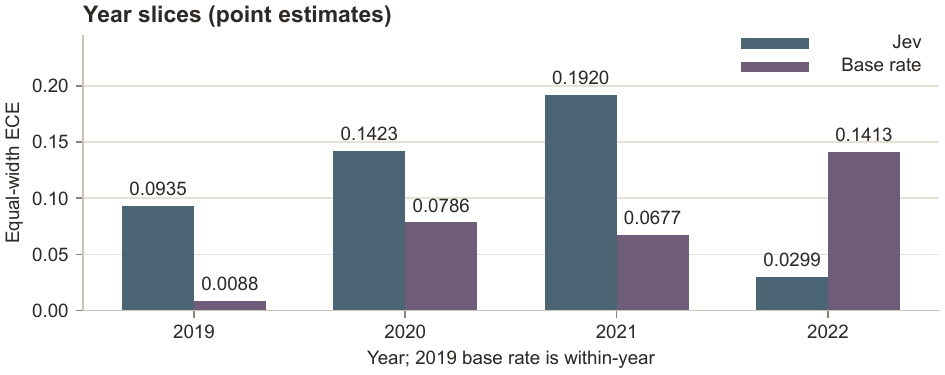}
\caption{Year-specific ECE comparisons across prompt variants and base controls on the 599-title panel.}\label{fig:stageB}
\end{figure}

\begin{figure}[!htbp]\centering
\includegraphics[width=\linewidth]{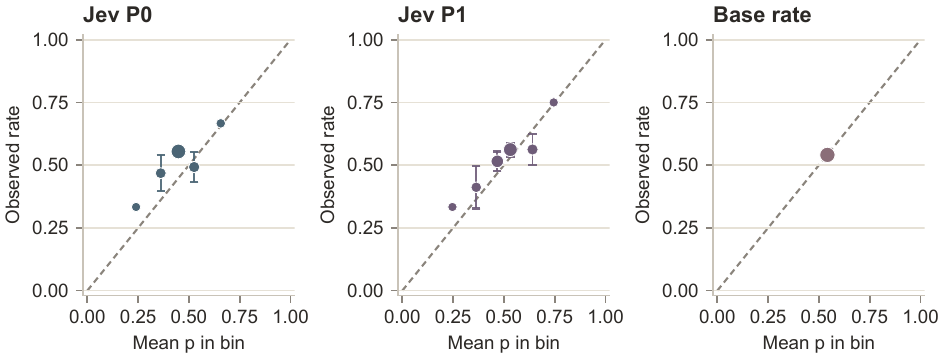}
\caption{Reliability diagrams for P0, P1, and base controls on the pooled 599-title sample.}\label{fig:stageB_reliability}
\end{figure}

\subsubsection{Full prompt suite}
The full prompt suite benchmarks 1{,}200 titles and 800 body inputs. P0 denotes default probability elicitation; P1 elicits probabilities within a multi-task call; P2a and P2b query complementary directional events; and P3 maps a discrete directional score to 0.70 or 0.30.

Table~\ref{tab:prompts} reports complete results across all arms. Prompt variations yield distinct calibration profiles: while P2b reduces ECE, coarse directional discretization (P3) introduces substantial distortion.

\begin{figure}[!htbp]\centering
\includegraphics[width=\linewidth]{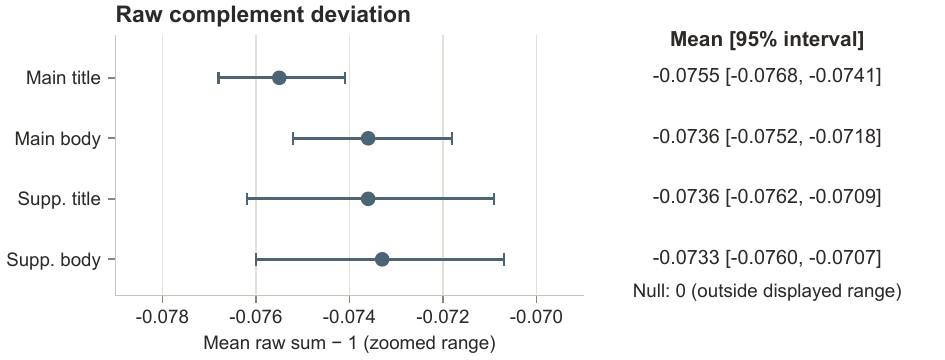}
\caption{Complementarity deviations $\mathrm{noul}_{P2a}+\mathrm{noul}_{P2b}-1$ with 95\% confidence intervals across prompt panels.}\label{fig:complement_deviations}
\end{figure}

Complementarity testing reveals consistent negative bias: raw sum deviations $\delta = \mathrm{noul}_{P2a} + \mathrm{noul}_{P2b} - 1$ concentrate tightly near $-0.075$, excluding zero across bootstrap intervals (Table~\ref{tab:complements} and Figure~\ref{fig:complement_deviations}).

\begin{table}[!htbp]\centering
\includegraphics[width=\linewidth]{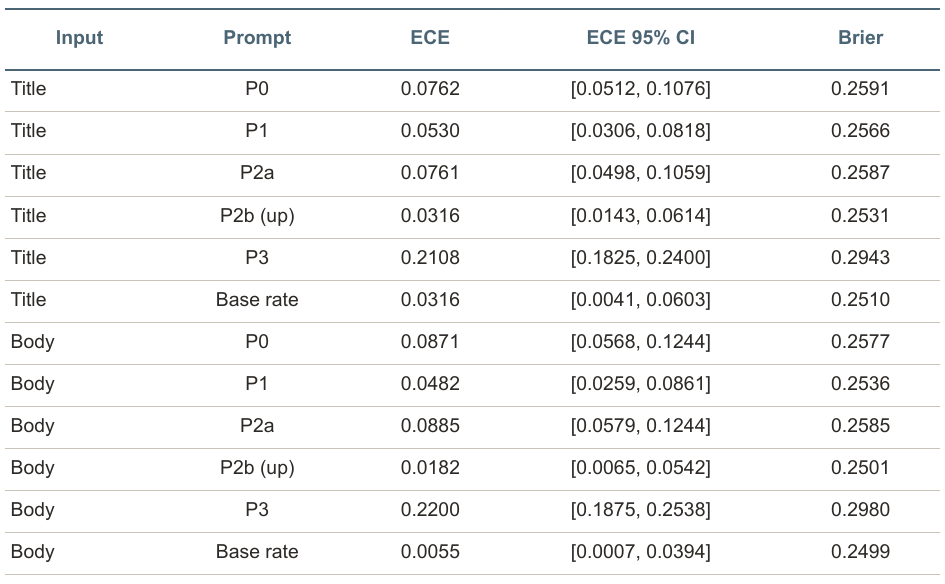}
\caption{Prompt suite comparison on 1{,}200 titles and 800 body inputs across distinct evaluation panels.}\label{tab:prompts}
\vspace{12pt}
\includegraphics[width=\linewidth]{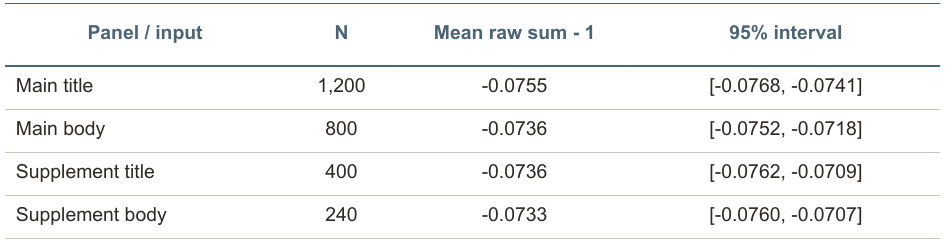}
\caption{Paired raw complement deviations $\mathrm{noul}_{P2a}+\mathrm{noul}_{P2b}-1$ with 1{,}000-resample bootstrap intervals (seed 42).}\label{tab:complements}
\end{table}

\begin{figure}[!htbp]\centering
\includegraphics[width=\linewidth]{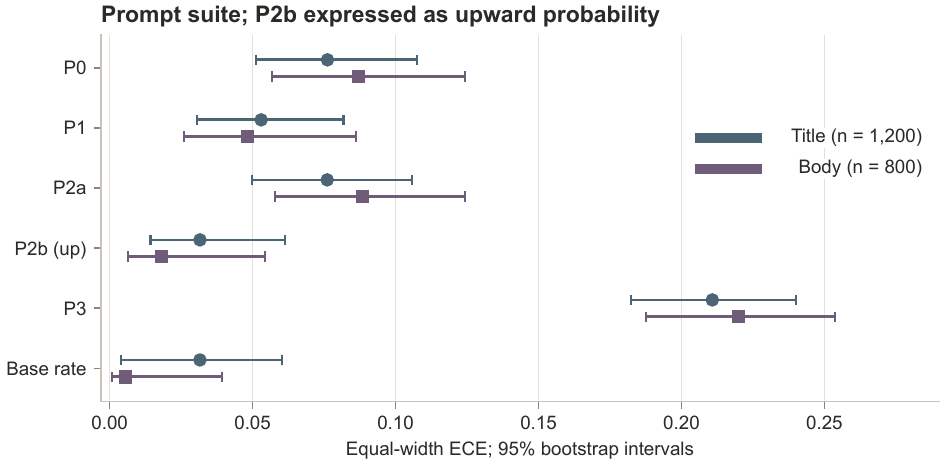}
\caption{ECE across prompt arms on main-title and main-body inputs.}\label{fig:prompts}
\end{figure}

\subsubsection{Consensus, length, lexicon, and sectors}
\begin{figure}[!htbp]\centering
\includegraphics[width=\linewidth]{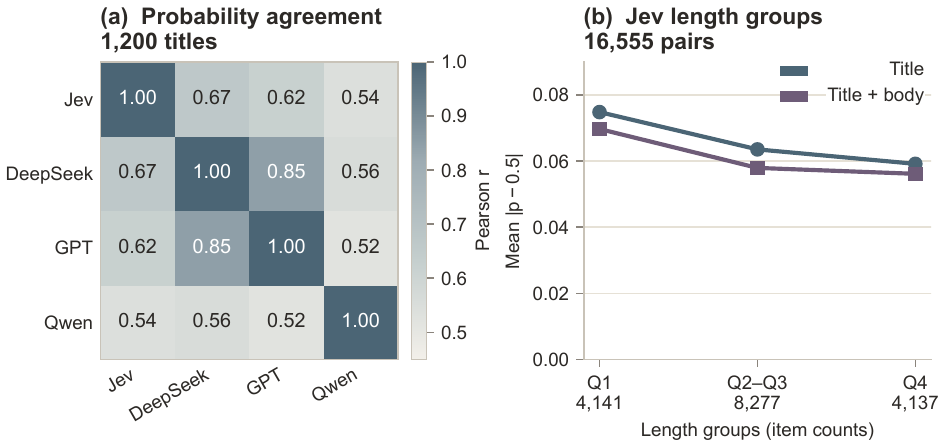}
\caption{Left: Cross-model probability correlation on 1{,}200 titles. Right: Jev confidence distance across input length quartiles ($N=16{,}555$).}\label{fig:mechanisms}
\end{figure}

\begin{figure}[!htbp]\centering
\includegraphics[width=\linewidth]{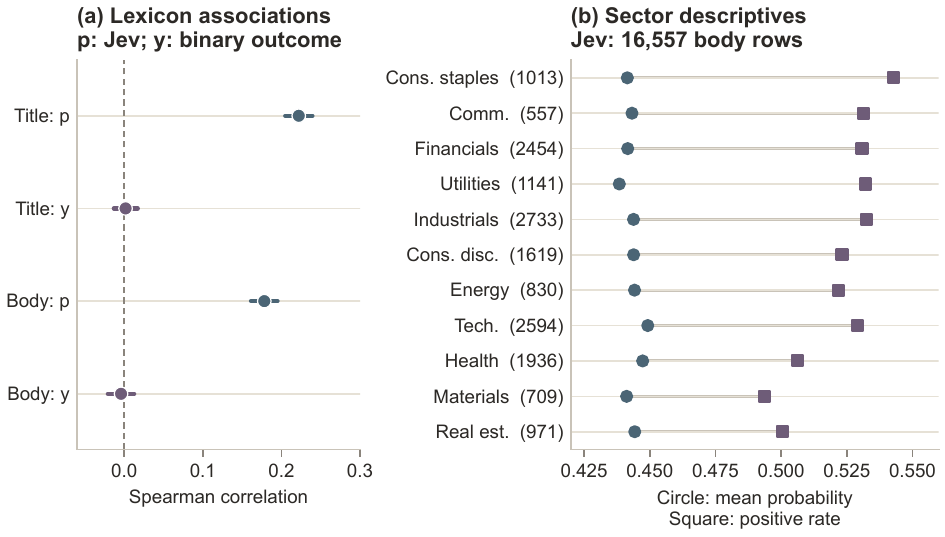}
\caption{Left: Lexicon correlations with Jev probabilities vs. next-session labels. Right: Sector-level mean probabilities vs. empirical positive frequencies.}\label{fig:mechanisms_b}
\end{figure}

Figures~\ref{fig:mechanisms} and~\ref{fig:mechanisms_b} summarize cross-model agreement and text-feature associations. On 1{,}200 shared titles, GPT and DeepSeek exhibit strong probability correlation ($\rho=0.849$) and substantial directional agreement (Cohen's $\kappa=0.747$). Jev correlates moderately with DeepSeek ($\rho=0.666$) and GPT ($\rho=0.622$).

An equal-weighted soft-voting ensemble across all four models achieves an ECE of 0.0448, a Brier score of 0.2531, and an AUC of 0.4846, highlighting that naive probability averaging does not resolve the headline noise problem.

The 16{,}555-item Jev text-length study groups inputs by character count: bottom quartile ($\le 2{,}092$), middle half, and top quartile ($\ge 5{,}609$). Confidence distance $|p-0.5|$ declines monotonically across groups (0.0698, 0.0580, 0.0562), reflecting probability compression on longer texts.

Correlations with the Loughran--McDonald financial sentiment dictionary score reach 0.222 on titles and 0.178 on full text, while dictionary correlation with the binary next-session return label is negligible ($\rho=0.0017$, 95\% CI $[-0.0133, 0.0172]$ on titles, and $\rho=-0.0040$, $[-0.0209, 0.0127]$ on title-plus-body). In sector breakdowns across 16{,}557 Jev body inputs, mean probabilities range from 0.438 to 0.449, remaining below empirical positive frequencies across all GICS sectors.

A SPY-excess label robustness check redefines positive events relative to index returns, altering 268 labels in the 1{,}200-title sample and 3{,}306 in the 16{,}555-item sample. Headline AUCs remain stable (Jev 0.486, DeepSeek 0.502, GPT 0.501, Qwen 0.491).

\subsubsection{Small-sample ranking comparison}
A separate small-sample ranking comparison spans 29 trading days and 11 portfolio dates. Jev directional score and probability Rank ICs are 0.069 ($t=0.47$) and $-0.041$ ($t=-0.27$), while bag-of-words ridge and momentum baselines yield $-0.014$ and $-0.103$. The limited number of dates restricts inference from this comparison; the main portfolio analysis uses the 1{,}228-day panel.

\subsubsection{Latency and leakage-oriented probes}
\begin{figure}[!htbp]\centering
\includegraphics[width=\linewidth]{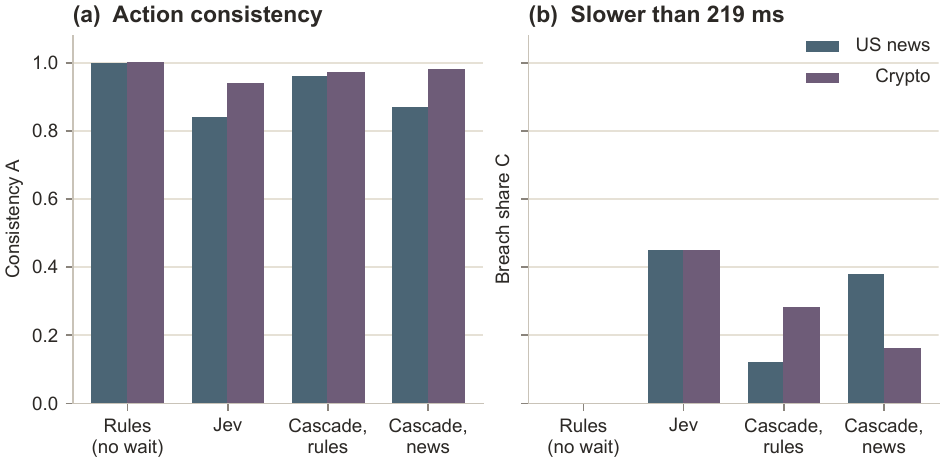}
\caption{Inference latency diagnostics at a 219.03 ms deadline: action consistency (left) and deadline breach rate (right).}\label{fig:latency}
\end{figure}

Latency simulations benchmark 100 historical API round trips (median 219.03 ms, 95th percentile 279.42 ms, maximum 371.40 ms). Action consistency measures decisions relative to zero-delay execution; deadline breaches track calls exceeding latency thresholds (Figure~\ref{fig:latency}). At a 219.03 ms deadline, Jev's consistency is 0.84 on US news and 0.94 on crypto data. At a 500 ms deadline, all systems achieve perfect consistency.

A 400-case memorization probe with balanced returns yields Jev probabilities between 0.44 and 0.49 (accuracy 0.50, Brier 0.2503). In a 400-item entity anonymization probe, 180 inputs undergo verified entity replacement, shifting ECE from 0.0475 to 0.0551. These probes provide local diagnostics of memorization and entity sensitivity.

\FloatBarrier

\subsection{Score recalibration: precise mathematical and empirical scope}\label{app:theory}
\subsubsection{AUC under order-preserving maps}
For positive and negative samples indexed by $+$ and $-$, empirical AUC is defined as
\begin{equation}
\mathrm{AUC}(p)=\frac{1}{n_+n_-}
\sum_{i:y_i=1}\sum_{j:y_j=0}
\left[\mathbf{1}\{p_i>p_j\}+\tfrac12\mathbf{1}\{p_i=p_j\}\right].
\end{equation}
A strictly increasing transformation $g$ preserves all orderings and ties identically, ensuring $\mathrm{AUC}(g(p))=\mathrm{AUC}(p)$. A non-decreasing map can collapse unequal predictions into ties. Denoting the count of discordant and concordant pairs mapped to ties by $N_{d\to t}$ and $N_{c\to t}$, the resulting change in AUC satisfies:
\begin{equation}
\mathrm{AUC}(g(p))-\mathrm{AUC}(p)
=\frac{N_{d\to t}-N_{c\to t}}{2n_+n_-}.
\end{equation}
The sign of this difference is unrestricted. For instance, a discordant pair (positive at 0.4, negative at 0.6) yields AUC zero; mapping both to 0.5 raises AUC to 0.5. Non-decreasing recalibration can therefore increase or decrease empirical AUC by merging distinct ranks into ties.

Temperature scaling $g_T(p)=\sigma(\mathrm{logit}(p)/T)$ for $T>0$ is strictly increasing, guaranteeing exact AUC invariance. A Platt transformation $\sigma(a+b\,\mathrm{logit}(p))$ preserves ordering if and only if $b>0$.

\subsubsection{Brier error and resolution}
Let $m(p)=E[Y\mid p]$. The conditional-expectation identity decomposes squared error:
\begin{equation}
E[(g(p)-Y)^2]=E[(g(p)-m(p))^2]+E[(m(p)-Y)^2].
\end{equation}
The first term measures discrepancy from the conditional event frequency given the original score; the second is the uncertainty remaining conditional on that score. Neither low ECE nor an AUC near 0.5 establishes independence between scores and outcomes.

For discrete predictions indexed by $k$, the finite-sample Murphy decomposition states:
\begin{equation}
\mathrm{BS}=\underbrace{\sum_k w_k(p_k-\bar y_k)^2}_{\mathrm{REL}}
-\underbrace{\sum_k w_k(\bar y_k-\pi)^2}_{\mathrm{RES}}
+\underbrace{\pi(1-\pi)}_{\mathrm{UNC}}.
\end{equation}
Grouping arbitrary varying forecasts into coarse bins requires additional terms to preserve this exact decomposition.

\subsubsection{Chronological recalibration results}
Chronological recalibration fits models on 2019--2021 observations ($N_{train}=59{,}709$, base rate 0.5299) and evaluates on 2022--2023 holdout data ($N_{test}=90{,}914$, base rate 0.5128). The baseline training-constant forecast yields an out-of-sample Brier score of 0.25012898.

\begin{table}[!htbp]\centering
\includegraphics[width=\linewidth]{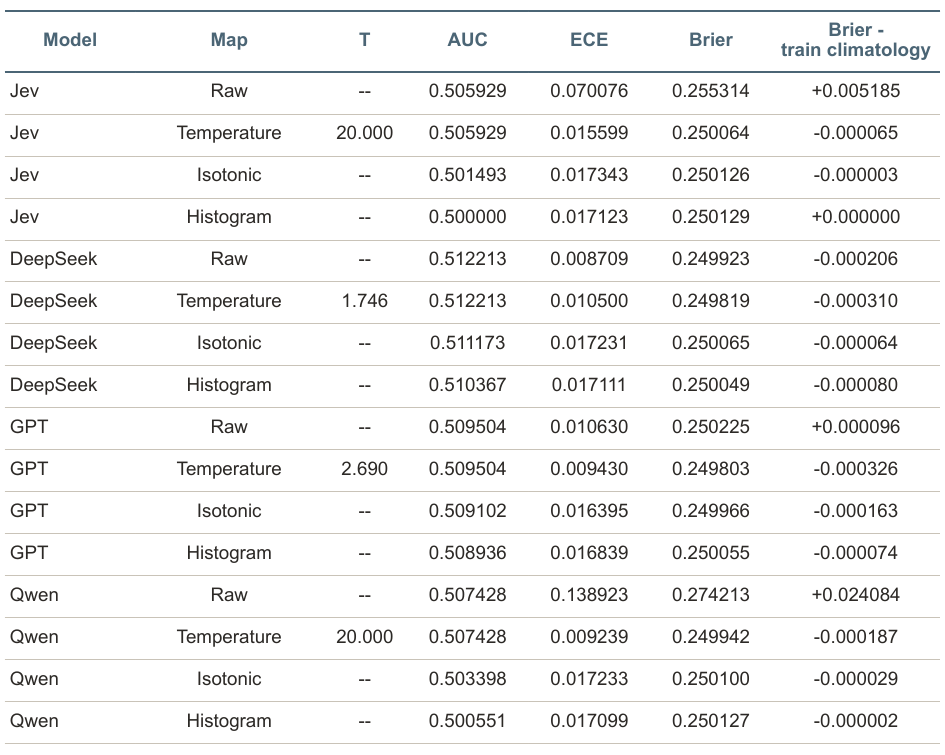}
\caption{Out-of-sample recalibration performance across temperature scaling, isotonic regression, and equal-frequency histograms ($N_{train}=59{,}709$, $N_{test}=90{,}914$).}\label{tab:recalibration}
\end{table}

Temperature scaling minimizes training Brier score over $[0.05, 20]$, reaching the search ceiling $T=20$ for Jev and Qwen, 1.746 for DeepSeek, and 2.690 for GPT. Raw AUC is invariant under temperature scaling. In this evaluation, isotonic regression reduces AUC through tie formation without introducing rank reversals. In-sample isotonic ECE reaches zero by construction, representing an algebraic property of stepwise fits rather than new out-of-sample predictive power.

\subsection{Selective prediction and consensus specifications}\label{app:gate}
Confidence is parameterized as distance from neutrality, $|p-0.5|$. Daily quantiles are computed endogenously without label leakage, retaining all observations tied at the threshold. The nominal evaluation grid spans 100\%, 50\%, 20\%, 10\%, and 5\% coverage (Tables~\ref{tab:selectivegrid}--\ref{tab:coveragegrid}).

\begin{table}[!htbp]\centering
\includegraphics[width=\linewidth]{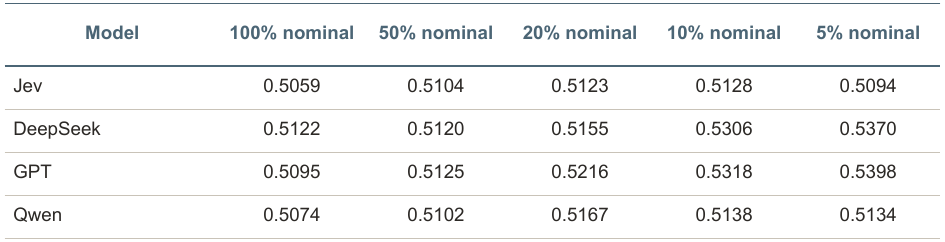}
\caption{Complete AUC grid on the 90{,}966-item 2022--2023 next-session-year evaluation slice.}\label{tab:selectivegrid}
\end{table}

\begin{table}[!htbp]\centering
\includegraphics[width=\linewidth]{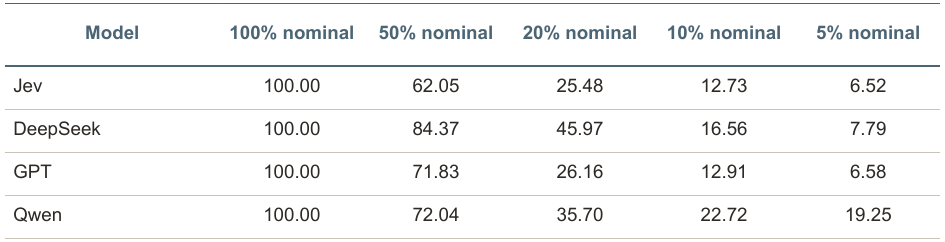}
\caption{Realized coverage percentages under threshold tie retention.}\label{tab:coveragegrid}
\end{table}

Because discrete probability distributions induce ties, realized coverage differs from nominal targets: at nominal 5\%, actual retention is 6.58\% for GPT, 7.79\% for DeepSeek, and 19.25\% for Qwen.

The joint consensus gate operates at the ticker-day level. Selection requires both GPT and DeepSeek to occupy their respective daily nominal top-20\% confidence tails and agree on strict direction ($\mathrm{sgn}(p-0.5)$). Joint selection retains 19{,}058 of 103{,}279 ticker-days (18.45\%). Requiring a minimum breadth of 10 names yields 906 book dates. Table~\ref{tab:gate} reports the resulting performance in Section~\ref{sec:selective}. Daily gated Rank IC reaches 0.0555 ($t=5.596$), with an average one-way turnover of 1.945.
\FloatBarrier

\subsection{Portfolio accounting, dependence, and holding windows}\label{app:books}
\subsubsection{Portfolio returns and prespecified sensitivities}
Table~\ref{tab:factorledger} details the main-book attribution across 1{,}228 trading days. Factor regressions estimate the spread directly, incorporating all six factors under five-lag Newey--West inference.

\begin{table}[H]\centering
\includegraphics[width=\linewidth]{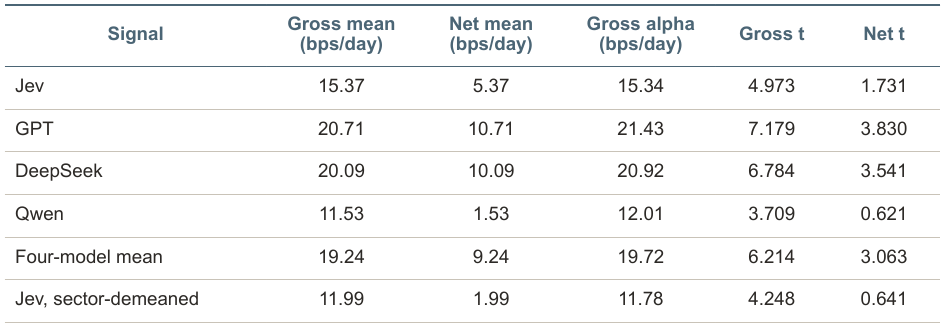}
\caption{Additional return and factor-alpha statistics for the primary 1{,}228-day portfolios.}\label{tab:factorledger}
\end{table}

\begin{table}[H]\centering
\includegraphics[width=\linewidth]{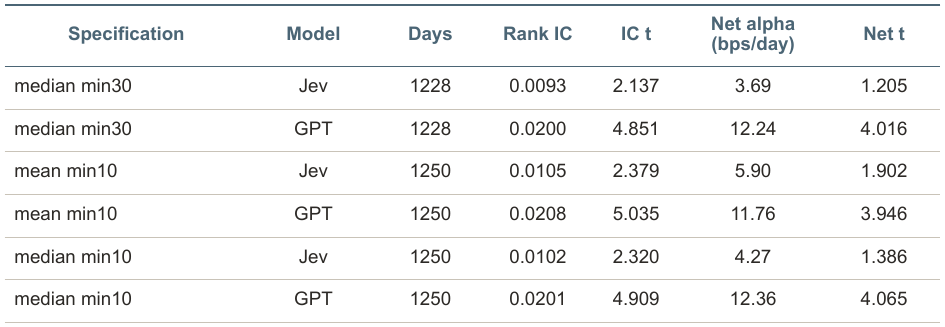}
\caption{Prespecified median aggregation and minimum-ten-stock sensitivities for the prespecified Jev/GPT primary comparison. Mean/minimum-30 is in the main table. The median/minimum-30 specification uses 1{,}228 dates, while the two minimum-10 variants use 1{,}250 dates. Fixed daily cost remains 10 bps.}\label{tab:factorsensitivity}
\end{table}

Under median aggregation and breadth thresholds of at least 10 stocks (1{,}250 dates), net alpha $t$-statistics for GPT and DeepSeek remain solidly above 3.0, confirming that performance is robust to cross-sectional construction choices.

\subsubsection{Measured turnover and missing windows}
One-way weight turnover is defined as $\tfrac12\sum_i|w_{i,T}-w_{i,T^-}|$, where $T^-$ denotes the preceding formation session. Missing constituents receive zero weight. The first formation date lacks a preceding weight vector and is omitted from measured-cost calculations.

Multi-day smoothing averages probabilities across consecutive panel dates. Requiring multi-day continuous histories reduces the qualifying calendar sample (retaining 516 dates for 2-day smoothing and 232 dates for 3-day smoothing). Table~\ref{tab:smoothing} characterizes this joint trade-off between turnover reduction and sample attrition.

\begin{table}[!htbp]\centering
\includegraphics[width=\linewidth]{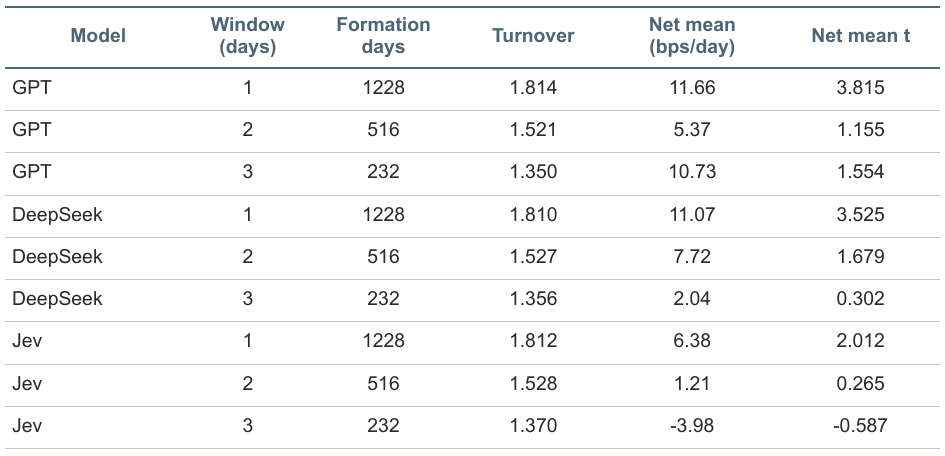}
\caption{Portfolio performance under multi-day signal smoothing across 1{,}228, 516, and 232 formation dates.}\label{tab:smoothing}
\end{table}

\subsubsection{Longer payoff windows and the delayed test}
Holding-horizon returns evaluate cumulative performance from the anchor close $C_a$ to close $C_{a+k}$ for $k \in \{1,2,3,5\}$ without intermediate rebalancing. Table~\ref{tab:holding} reports overlapping holding-window payoffs. DeepSeek maintains a positive net return at 5 days ($t=2.020$), while GPT attenuates ($t=0.704$).

\begin{table}[!htbp]\centering
\includegraphics[width=\linewidth]{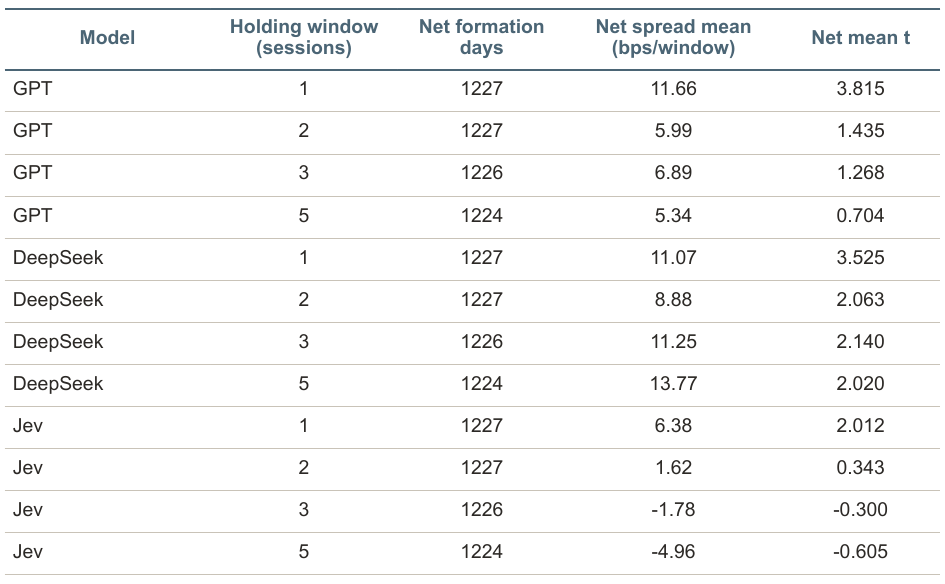}
\caption{Unsmoothed holding-window returns across 1, 2, 3, and 5 trading days under measured turnover costs.}\label{tab:holding}
\end{table}

The execution-delayed specification ($C_T \to C_{T+1}$) preserves all 1{,}228 formation dates, confirming that ranking efficacy attenuates rapidly once the initial session has concluded.

\subsubsection{Price-window discrimination and timestamp coverage}
Table~\ref{tab:windowauc} presents item-level AUC decompositions for overnight and open-to-close windows across 149{,}926 qualifying items. Overnight AUC significantly exceeds 0.5 for GPT and DeepSeek, whereas intraday intervals span chance.

\begin{table}[!htbp]\centering
\includegraphics[width=\linewidth]{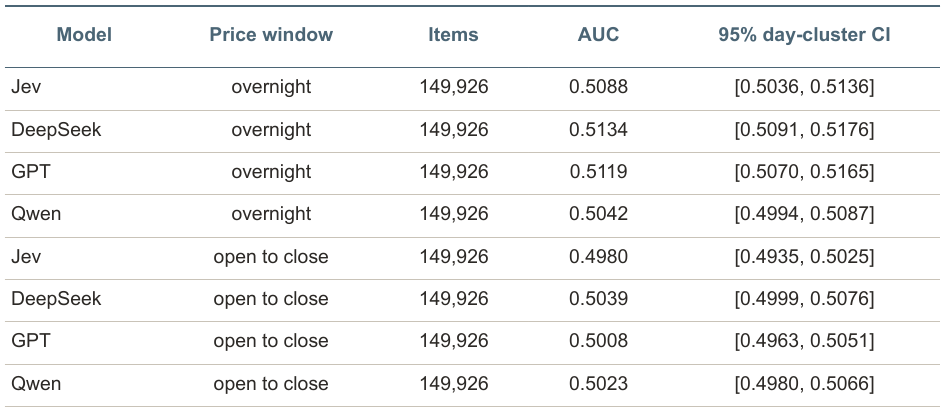}
\caption{Item-level AUC for overnight and intraday windows with cluster-bootstrap confidence intervals ($N=149{,}926$).}\label{tab:windowauc}
\end{table}

Of the 232 available timestamp records, 70 fall within the prescribed availability window and 162 outside it. All map to two next-session dates in December 2023, and the 70 inside-window records produce only one retained portfolio day. These records describe these two specific sessions and do not establish full-panel executability.
\FloatBarrier

\subsection{Cost assumptions, legs, and contextual slices}\label{app:context}
\subsubsection{Constant and tiered costs}
Let $s_\alpha$ be the Newey--West standard error of the gross factor alpha. The constant daily friction setting the net alpha statistic to $t=2.0$ is $c_{t=2}=10^4(\hat\alpha_g-2s_\alpha)$ bps. Distinctly, the friction offsetting the sample gross spread mean is $10^4\bar R_g$ bps.

Dollar-volume tiers partition equities into terciles based on trailing 60-day median dollar volume (price times volume). The 2/10/20 and 2/10/30 schedules deduct corresponding round-trip basis points per held name. Days containing held assets with missing volume histories are excluded (1{,}188 days for GPT, 1{,}195 days for DeepSeek).

\subsubsection{Long and short excess components}
Excess returns are measured relative to the equal-weighted eligible cross-section $r_{xs}$: long excess is $r_{long}-r_{xs}$ and short excess is $r_{xs}-r_{short}$. Both legs contribute positively across models (Table~\ref{tab:legs}).

\begin{table}[!htbp]\centering
\includegraphics[width=\linewidth]{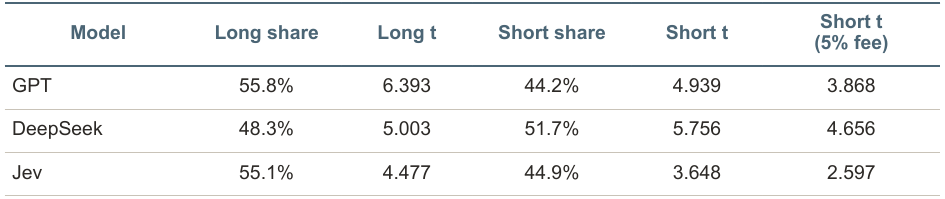}
\caption{Attribution across long and short portfolio legs relative to the equal-weighted cross-sectional benchmark across 1{,}228 dates.}\label{tab:legs}
\end{table}

Deducting an illustrative 5\% annual borrow fee ($500/252 \approx 1.98$ bps/day) preserves statistically significant short-side mean excess returns relative to the equal-weighted cross-sectional benchmark for GPT, DeepSeek, and Jev ($t>2.0$).

\subsubsection{Earnings-related words}
A case-insensitive regex identifies articles matching \texttt{earnings}, \texttt{eps}, \texttt{beat}, \texttt{miss}, or \texttt{earnings report}, tagging 59.4\% of articles and 61.3\% of ticker-days. Evaluating dates with at least 15 stocks in both subsets (1{,}069 dates) shows that Rank IC is significantly higher on earnings news (Table~\ref{tab:earnings}). The earnings-word subset has higher Rank IC under this text-based partition.

\begin{table}[!htbp]\centering
\includegraphics[width=\linewidth]{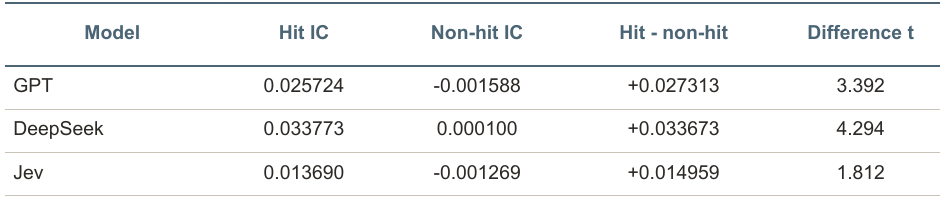}
\caption{Paired daily Rank IC differences between earnings-related and non-earnings news across 1{,}069 shared trading dates.}\label{tab:earnings}
\end{table}

\subsubsection{Dollar volume and market states}
Conditioning on trailing dollar-volume terciles (1{,}085 shared dates) indicates that model ranking power is broadly distributed across liquidity strata, with low-minus-high differences showing no statistically significant concentration under these partitions (Table~\ref{tab:liquidity}).

\begin{table}[!htbp]\centering
\includegraphics[width=\linewidth]{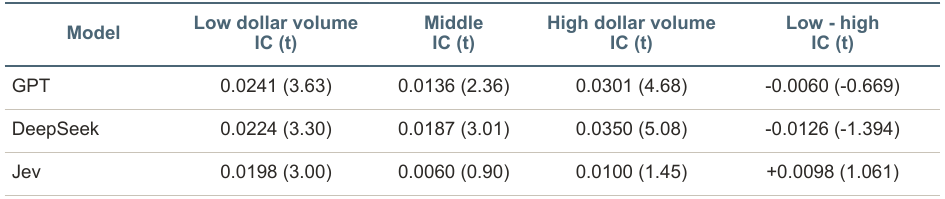}
\caption{Rank IC across trailing dollar-volume terciles and paired low-minus-high contrasts across 1{,}085 dates.}\label{tab:liquidity}
\end{table}

Market regime conditioning partitions dates by trailing 20-day SPY realized volatility and contemporaneous market returns (Table~\ref{tab:stress}). Overnight Rank IC remains positive in the lowest market-return tercile, describing retained relative ordering during broader market downturns.

\begin{table}[!htbp]\centering
\includegraphics[width=\linewidth]{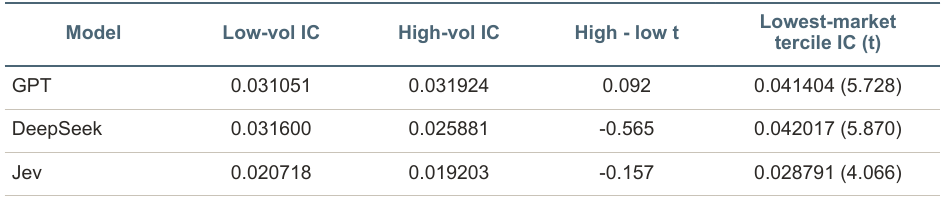}
\caption{Overnight Rank IC conditioned on trailing market volatility terciles and contemporaneous market return states.}\label{tab:stress}
\end{table}
\FloatBarrier

\subsection{Additional null and incremental-information checks}\label{app:additional}
\subsubsection{Reversal phrases in negative text}
Within an isolated stratum of 3{,}856 highly negative articles (negative token rate $\ge 75$th percentile, zero positive tokens), an automated rule identifies 80 articles featuring sentiment reversal constructions. Mean stated probabilities within this targeted stratum do not exhibit statistically significant shifts across reversal constructions, reflecting sampling constraints in the isolated 80-item subset (Table~\ref{tab:reversal}).

\begin{table}[!htbp]\centering
\includegraphics[width=\linewidth]{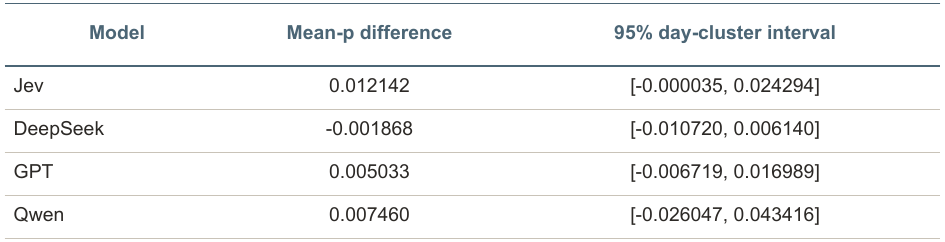}
\caption{Difference in mean stated probabilities for reversal vs. non-reversal text within the high-negative stratum ($B=2{,}000$ cluster resamples).}\label{tab:reversal}
\end{table}

\subsubsection{Disagreement and realized volatility}
We evaluate whether cross-model disagreement forecasts next-session price volatility across 102{,}704 ticker-days (Table~\ref{tab:disagreement}). Disagreement is parameterized via model variance, binary entropy, and sign discordance. Regressions control for lag-one and lag-five absolute returns and high--low ranges. Dependent variables are next-session absolute return and $(H-L)/C$.

\begin{table}[H]\centering
\includegraphics[width=\linewidth]{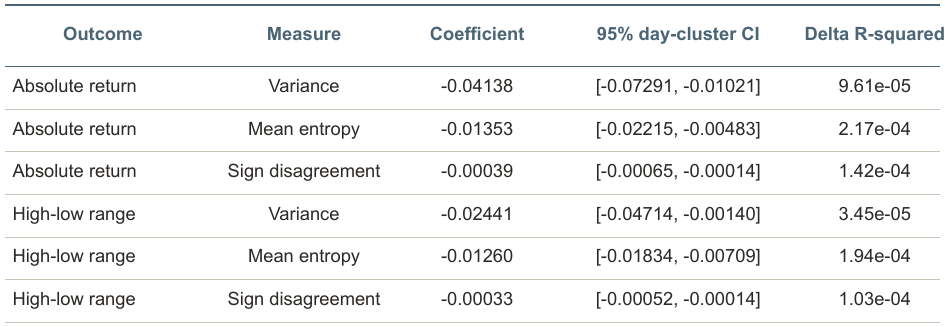}
\caption{Regressions of next-session absolute return and high--low range on cross-model disagreement metrics across 102{,}704 ticker-days under cluster-bootstrap inference.}\label{tab:disagreement}
\end{table}

Estimated coefficients are consistently negative with confidence intervals excluding zero, though incremental explanatory power remains modest ($R^2$ increments of $3.45\times10^{-5}$ to $2.17\times10^{-4}$). In abnormal trading volume regressions, model variance intervals span zero, while entropy coefficients are negative. Incremental explanatory power is small in these regression specifications.

\FloatBarrier
\end{document}